\documentclass{aa}

\usepackage{booktabs}
\usepackage{orcidlink}
\usepackage[varg]{txfonts}
\usepackage{enumitem}
\usepackage{upgreek}

\begin{document}

\title{Giant planet demographics from a radial-velocity sample of 1167 FGK dwarfs: occurrence rates, planet and stellar dependencies}
\titlerunning{Giant planet demographics from a radial-velocity sample of 1167 FGK dwarfs}

\authorrunning{L. Naponiello}

\author{L.~Naponiello\inst{1}\thanks{Corresponding author: \email{luca.naponiello@inaf.it}}
        \and A.~S.~Bonomo\inst{1}
        \and B.~Bitsch\inst{2}
        \and A.~Sozzetti\inst{1}
        \and R.~Wittenmyer\inst{3}
        \and M.~Pinamonti\inst{1}
}

\institute{INAF -- Osservatorio Astrofisico di Torino,
           via Osservatorio 20, 10025 Pino Torinese, Italy
           \and 
           Department of Physics, University College Cork, Cork, T12 R229, Ireland
           \and 
           University of Southern Queensland, Centre for Astrophysics, West Street, Toowoomba, QLD 4350, Australia
}

\date{Received August 4, 2026 / Accepted December dd, 2026.}

\abstract
  {The statistical properties of giant planets ($0.3 \leq M_p \leq 20\,M_\mathrm{Jup}$) across all orbital separations hold the key to unraveling the dominant mechanisms of planet formation and subsequent dynamical evolution.}
  {We aim to establish a complete, robust demographic census of giant planets orbiting a sample of 1167 FGK dwarf stars.}
  {Using the comprehensive stellar sample and 2D completeness maps from a previous work, we computed rigorous, inverse-detection-efficiency corrected occurrence rates. We uniquely modelled the underlying demographic distributions using smooth broken power laws and exponentials to mathematically constrain population turnovers along with planet and stellar dependencies.}
  {Based on 189 confirmed giant planets within 10 au, we determine integrated occurrence rates of $1.29^{+0.28}_{-0.39}\%$ (Hot), $3.17^{+0.46}_{-0.57}\%$ (Warm), and $10.28^{+0.85}_{-0.93}\%$ (Cold Jupiters). The mass and semimajor axis distributions reveal distinct morphological turnovers: a broad mass peak at $\sim 1-2.5\,M_\mathrm{Jup}$ followed by a steep drop-off ($\propto m^{-1.9}$) for larger masses, and a spatial pile-up at $a \sim 2.5\,\mathrm{au}$. A 2D mapping of the parameter space reveals that stellar metallicity acts as the primary bottleneck for giant planet occurrence, while stellar mass plays a modulating role. Conversely, the final planet mass correlates weakly with stellar mass and does not show strong dependence on metallicity.}
  {The mass and spatial turnovers pinpoint the efficiency limits of runaway gas accretion and the optimal physical scale for migration pile-up. Our findings physically decouple the formation trigger from the final planetary mass: highly metal-enriched environments are a prerequisite to efficiently assemble massive cores, whereas the ultimate mass acquired during runaway gas accretion is primarily limited by the global disk gas budget (traced by $M_\star$). Finally, the presence of a high-eccentricity tail exclusively within metal-poorer single architectures, combined with the demographic excess of isolated giants, provides compelling evidence that chaotic planet-planet scattering plays an important role in sculpting final planetary architectures.}

\keywords{planets and satellites: gaseous planets --
          planetary systems: formation --
          stars: statistics -- stars: solar-type --
          methods: statistical -- techniques: radial velocities}

\maketitle
\nolinenumbers

\section{Introduction}
\label{sec:intro}

Gaseous giant planets (GPls), that is planets with a mass of $0.3 \leq M_p \leq 20\,M_\mathrm{Jup}$, were the first to be discovered by radial-velocity (RV) surveys, as they induce strong Doppler signals, especially at relatively small orbital separations (e.g., \citealt{Wright&Gaudi2013}). Although more and more attention is being paid to the characterization of both the abundant small planets (i.e. super-Earths and sub-Neptunes) and the terrestrial ones, especially in their habitable zone, the study of the properties of GPls and of their dependences on stellar and planet parameters remains extremely interesting for various reasons, as follows.

Firstly, GPls likely account for most of the solid and gaseous mass of the protoplanetary disks that goes on to form planets. The relation between planet and disk mass budgets may yield important clues on planet formation mechanisms and timescales (e.g., \citealt{Najita&Kenyon2014, Manara2018, Mulders2021}).

Secondly, the relation between GPls and stellar metallicity (e.g., \citealt{Santos2004, Fischer2005, Sousa2011, Mortier2013}), or mass (e.g., \citealt{Johnson2010}), sheds light on the main mechanism to form planets. In particular, the increase of GPl occurrence rate with stellar metallicity and mass is consistent with 
    the core-accretion formation model \citep{Pollack1996,Ida2004}, possibly boosted by pebble accretion (e.g., \citealt{Johansen&Lambrechts2017} and references therein). Indeed, a higher stellar metallicity implies a higher solid surface density in the protoplanetary disc, accelerating the growth of planetary cores to the runaway gas accretion threshold. A higher stellar mass usually implies a higher solid and gas budget in the protoplanetary disk, which is needed again for the planet cores to form and grow into a gas giant. However, it is still not clear to what extent the stellar metallicity and mass affect the final mass of the GPls or the mass budget of a planetary system.

Thirdly, the distribution of GPl orbital parameters such as semi-major axis (e.g., \citealt{Fernandes2019, Fulton2021}) and eccentricity (e.g., \citealt{Carrera2019}), as well as the dependence of eccentricity on planet (e.g., multiplicity; \citealt{Rosenthal2024}) and stellar (e.g., metallicity; \citealt{Dawson&Murray-Clay}) parameters, reflect the combined result of GPl formation and subsequent migration. GPl migration may be gentle, when it is driven by interactions between the GPl and the protoplanetary disk (e.g., \citealt{Paardekooper2023} and references therein), or violent, when it is caused by planet-planet interactions (high-eccentricity migration; e.g., \citealt{Bonomo2017, Dawson2018} and references therein). These two different types of migration lead to different outcomes in the GPl semi-major axis and eccentricity distributions.

Last but not least, GPl formation and migration may affect the properties and the formation of both small (super-Earths and sub-Neptunes) and terrestrial planets (e.g., \citealt{Izidoro2015, Lambrechts2019, Schlecker2021, Bitsch2023, Best2024, Danti2025}). Even though outer GPls (or cold Jupiters, CJs) seem to have no particular deleterious effects on the presence of small planets -- on the contrary, CJs may occur more frequently in small planet systems around host stars with super-solar metallicity ($\rm [Fe/H] > 0.1$\,dex) and mass ($M_\star > 1 M_\odot$) \citep{Bonomo2025, BryanLee2025} -- the CJ eccentricities clearly affect the orbital configurations of inner small planets: the higher their eccentricity, the lower the small planet multiplicity (see, e.g., Fig.~3 in \citealt{Bonomo2025}). Concerning the terrestrial planets, the parameters of any CJs regulate both the number of asteroid impacts  (e.g., \citealt{Horner&Jones2009, Horner&Jones2012}) and the amount of water released onto them (e.g., \citealt{Kane&Wittenmyer2024}) .



Previous studies of GPl demography were carried out with individual RV campaigns such as the Anglo-Australian Planet Search (AAT; \citealt{Wittenmyer2020}) or the California Legacy Survey (CLS;  \citealt{Rosenthal2021, Fulton2021}). \citet[][ hereafter B25]{Bonomo2025} recently assembled the largest RV sample to date, which contains 1167 solar-type (FGK dwarf) stars, by  merging the AAT, CLS, and HARPS \citep{Mayor2011,Trifonov2020} surveys. B25 used this sample as a comparison sample to measure the frequency of CJs in systems harboring inner small planets. However, this sample is ideally suited for a broader characterization of GPl demography, by using the same detection sensitivity (or completeness) maps in the semi-major axis vs. mass $(a, M_p)$ plane  computed by B25 for each of the 1167 stars. Investigating GPl demography would also allow us to better understand any correlations between GPls and other types of planets.

In this work, we investigate GPl demography with the aforementioned large sample by (i) redetermining the GPl occurrence rate as a function of semi-major axis and its turnover, (ii) refining the relation between GPl frequency and stellar metallicity and mass, (iii) deriving the GPl mass distribution and searching for possible correlations between GPl mass and stellar mass and metallicity, (iv) deriving the intrinsic GPl multiplicity, and (v) investigating the eccentricity distribution as a function of stellar parameters and GPl multiplicity. We then conclude about the constraints that this demographic study implies on the formation and migration of GPs.

\begin{figure*}[!ht]
    \centering
    \includegraphics[width=0.8\linewidth]{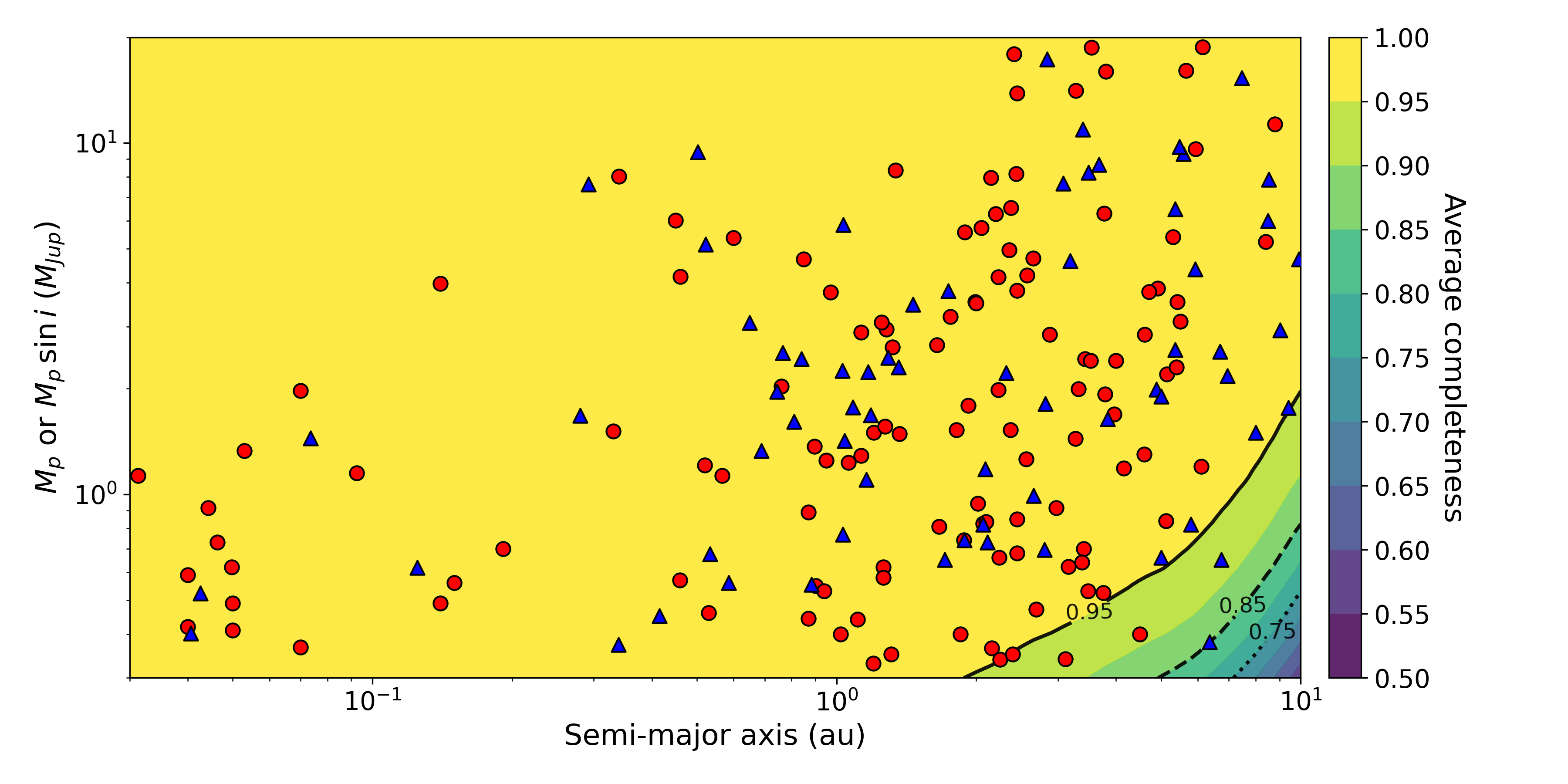}
    \caption{Distribution of the 189 confirmed GPls (red circles and blue triangles for isolated and multiple giant systems, respectively) in the mass versus semimajor axis plane, superimposed on the average 2D completeness map of the B25 sample. The background color gradient denotes the mean survey sensitivity, while black contour lines highlight the 95\%, 85\%, and 75\% detection probability thresholds.
    }
    \label{fig:giants_comp}
\end{figure*}

\section{Stellar sample and planet catalogue}
\label{sec:data}

\subsection{The B25 comparison sample}
\label{ssec:sample}

The comparison sample of B25 consists of FGK dwarfs drawn from three large RV surveys, filtered according to the quality cuts listed in B25\footnote{At least one publicly available RV dataset with more than 20 measurements and a baseline $\Delta T \geq 1\,\mathrm{yr}$. 
}: AAT ($N_\star = 196$ out of 203), CLS ($N_\star = 402$ out of 719), and the HARPS survey ($N_\star = 782$ out of $\sim3000$)\footnote{All the M dwarfs of the CLS and HARPS surveys were excluded by construction.}. After merging these surveys and removing duplicated targets, the final sample contains 1167 unique stars, with an average of 154 observations, a mean (median) temporal baseline of 14.1 (13.4) years, and $\lesssim 1.5$\,m\,s$^{-1}$ of formal RV uncertainty. The temporal sampling is often non-uniform, with a large fraction of the observations concentrated in the first years of monitoring and a smaller number of measurements acquired in subsequent years to probe long-term variability and possible trends. 

Stellar masses range from $0.6$ to $\sim 1.5\,M_\odot$ and metallicities from $[\mathrm{Fe/H}] \approx -1.5$ to $+0.5\,\mathrm{dex}$, making the sample broadly representative of the solar neighbourhood (Fig.~A.1 of B25). For the present analysis we use the stellar masses and metallicities compiled by B25 from the Hypatia catalogue\footnote{\url{https://hypatiacatalog.com/}} \citep{Hinkel2014}, together with the per-star RV baselines and measurement counts that enter the completeness calculation.

\subsection{Giant planet catalogue}
\label{ssec:nea}

We queried the NASA Exoplanet Archive\footnote{\url{https://exoplanetarchive.ipac.caltech.edu/}; query executed in May 2026.} retaining all entries with \texttt{default\_flag=1} and selecting confirmed planets with $0.3 \leq M_p \sin i \leq 20\,M_\mathrm{Jup}$ within 10\,au. We adopted best-fit orbital parameters (semimajor axis, orbital period, eccentricity) from the same table, but we cross-checked the selected solutions against the literature and adopted \citealt{Weiss2024} for Kepler-129 and Kepler-92, as it provides a larger set of RV measurements and more comprehensive analyses. 
After cross-matching with the B25 sample, we find 189 GPs, divided as hot Jupiters (HJs; $a<0.1\,\mathrm{au}$), warm Jupiters (WJs; $0.1\leq a<1\,\mathrm{au}$) and cold Jupiters (CJs; $1\leq a\leq10\,\mathrm{au}$), orbiting 154 unique host stars. Table~\ref{tab:categories} summarises the planet counts by orbital category, while Fig.~\ref{fig:giants_comp} shows their distribution and the average survey completeness. Notably, owing to the extended temporal baseline and high RV precision of the B25 sample, this completeness landscape is improved compared to previous seminal censuses such as \citet{Fulton2021}. Our survey maintains robust sensitivity ($\gtrsim 50\%$) down to Saturn-mass planets (${\sim} 100\,M_\oplus$) well beyond the water-ice line for solar-type stars (compared to $a \lesssim 1\,\mathrm{au}$ in \citealt{Fulton2021}).

An intriguing feature of the distribution is the apparent paucity of planets in the upper-left region of the diagram, corresponding to relatively massive planets on very short-period orbits. One possible explanation is that planets reaching such small orbital separations (e.g. $a \lesssim 0.1$\,au) are commonly delivered there through dynamical scattering followed by tidal evolution. In these scattering events, the least massive planet is preferentially scattered onto highly eccentric orbits \citep[e.g.,][]{Beauge2013}, making it the most likely candidate to evolve into a close-in planet.

\section{Methods}
\label{sec:methods}

\subsection{Completeness maps}
\label{ssec:completeness}

For each star $i$, B25 computed a $30 \times 30$ grid of detection completeness $C_i(a_j, m_j)$ over the ranges $a = 1$--$10\,\mathrm{au}$ and $m = 0.3$--$20\,M_\mathrm{Jup}$, by means of injection-and-recovery simulations on the individual RV time series (full details in Sect.~3 of B25 and Sect.~3.5 of \citealt{Bryan2019}). In summary, each cell represents the fraction of simulated planetary signals at that $(a, m)$ position that are recovered through a $\Delta\mathrm{BIC}$ criterion: if $\Delta\mathrm{BIC}>10$ in favor of the model with the planet-induced signal (either a Keplerian, a slope, or a quadratic trend) against a constant model, we recorded a detection of the simulated signal, otherwise its non-detection. To extend the analysis to HJs and WJs at $a < 1$\,au, we note that, for these close-in orbits, the RV amplitude $K \propto m/\sqrt{a}$ is large and the signal would be easily detected in our dataset. We therefore assign $C_i(a_j<1\,\mathrm{au}, m_j) = 1$, an approximation that has a negligible effect on the completeness-corrected occurrence rates, considering that $\overline{C}\sim1$ already at $a \gtrsim 1\,\mathrm{au}$ (Fig.\,\ref{fig:giants_comp}).

\subsection{Occurrence rate estimation}
\label{ssec:occurrence}

We evaluate planet demographics using the inverse-detection-efficiency method \citep{Howard2012,Fulton2021} in its per-planet form. In this approach, each detected planet $j$ is assigned a weight equal to the inverse of the survey completeness at its location in the parameter space ($1/C_j$), accounting for the fact that planets with lower detection probabilities are underrepresented in the observed sample. The overall occurrence rate is then estimated by summing the individual weights and normalizing by the total number of surveyed stars. For a given parameter bin $k$, the completeness-corrected number of planets per 100 stars is calculated as:

\begin{equation}
  \label{eq:np100}
  \eta=\frac{N_p}{100} = \frac{100}{N_{\star,k}} \sum_{j\,\in\,\mathrm{bin}\,k} \frac{1}{C_j}\,,
\end{equation}

\noindent where $N_{\star,k}$ is the number of survey stars relevant to bin $k$. The term $C_j$ represents the survey-averaged detection probability for a planet with the exact semimajor axis and mass of planet $j$:

\begin{equation}
  \label{eq:neff}
  C_j = \frac{1}{N_\star} \sum_{i=1}^{N_\star} C_i(a_j, m_j)\,.
\end{equation}

The occurrence rate $f$ (i.e., the fraction of stars hosting at least one GPl in a given bin) is computed by counting each unique host star only once, regardless of its planetary multiplicity. To account for the observational limits of the survey, the nominal sample size $N_\star$ is penalized to define the effective number of stars successfully searched, $N_\mathrm{eff}$:

\begin{equation}
    N_\mathrm{eff} = \sum_{i=1}^{N_\star} C_{i, j},
\end{equation}

\noindent where $C_{i, j}$ is the recovery probability for the $i$-th star evaluated in the $j$-th planetary parameter bin. The occurrence rate is therefore explicitly given by the ratio:

\begin{equation}
    f = d / N_\mathrm{eff},
\end{equation}

\noindent where $d$ is the number of unique host stars (i.e., the successful detections). Uncertainties are derived from the Beta-distribution quantiles corresponding to the $1\sigma$ confidence interval for a binomial fraction \citep{Cameron2011}. Specifically, following \citet{Bonomo2023}, we compute the posterior distributions for both $f$ and $\eta$ given $d$ corresponding detections out of $N_\mathrm{eff}$ effective trials. We then report the 16th and 84th percentiles of these distributions as the lower and upper $1\sigma$ uncertainties.

\subsection{Demographic modeling and Bayesian framework}
\label{ssec:fits}

To model the demographic trends across both logarithmic (i.e., planet mass, semimajor axis) and linear (i.e., stellar mass, metallicity) parameter spaces, we adopt a unified Bayesian framework. The choice of functional form is guided by the observed shape of the distributions, as indicated by the corresponding histograms, and by the scale of the parameter. We adopt smooth broken power laws (SBPLs) for distributions showing changes in slope or turnover features, and exponential functions (e.g., $f \propto 10^{\,\beta x}$) when the observed trend is approximately exponential over the considered range.

To explore the parameter space, we utilize the dynamic nested sampling algorithm implemented in the \texttt{dynesty} package \citep{Speagle2020}. This method provides a robust estimation of the posterior distributions and avoids the need for arbitrary initializations (burn-in phases) typically associated with standard Markov chain Monte Carlo (MCMC) methods. Furthermore, nested sampling naturally yields the direct computation of the Bayesian evidence. 
We model the derived occurrence rates via a Gaussian log-likelihood, weighting each bin by the average of its $1\sigma$ binomial uncertainties. The reported best-fit parameters correspond to the Maximum A Posteriori (MAP) estimate.

\begin{table}[bht]
  \caption{Occurrence rates of giant planets in different orbital categories in the B25 comparison sample.}
  \label{tab:categories}
  \centering
  \begin{tabular}{lccccc}
    \toprule\toprule
     & $a\,\mathrm{(au)}$ & $N_\mathrm{planets}$ & $N_\mathrm{hosts}$ & $f\,(\%)$ & $\eta$ \\
    \midrule
    HJs & $< 0.1$ & 15 & 15 & $1.29^{+0.28}_{-0.39}$ & $1.29\pm0.33$ \\
    WJs & $0.1$--$1$ & 38 & 37 & $3.17^{+0.46}_{-0.57}$ & $3.26\pm0.53$ \\
    CJs & $1$--$10$ & 136 & 120 & $10.28^{+0.85}_{-0.93}$ & $11.6\pm1.0$ \\
    \midrule
    Total & $\leq 10$ & 189 & 154 & $13.2\pm1.0$ & $16.2\pm1.2$ \\
    \bottomrule
  \end{tabular}
  \tablefoot{$N_\mathrm{hosts}$ for the total sample does not equal the sum of the individual categories, as some systems host planets in multiple categories.}
\end{table}

\section{Results}
\label{sec:results}

\subsection{Occurrence rates}
\label{ssec:overall}

The completeness-corrected, integrated total occurrence ($f$) and number of planets per 100 stars ($\eta$) at the averaged metallicity and mass of our large sample, namely $\overline{\rm [Fe/H]}=-0.072\pm0.009$\,dex and $\overline{M_\star}=0.994\pm0.004\, \rm M_\odot$ (B25), are shown in Table\,\ref{tab:categories}. The average stellar metallicity is close to the peak metallicity of approximately $-0.1$\,dex in a volume-limited sample of the solar neighborhood (e.g., \citealt{Sousa2011}).

A comparison with the CLS results from \citet{Fulton2021} is not straightforward because of the broader mass range $M_p\simeq0.1-20\,\rm M_{Jup}$, with respect to the one considered by us, \citet{Wittenmyer2020}, \citet{Zhu2022}, and \citet{LiZhu2026}. By comparing our occurrence rates with some of the most recent estimates from RV campaigns for the same GPl mass definition and similar metallicity distributions (B25), we note that (i) our $f_\mathrm{HJ}$ and $f_\mathrm{WJ}$ are in excellent agreement with those from \citet{Wittenmyer2020}, namely $\sim1.5\,\%$ and $\sim2.7\,\%$, respectively, and with the weighted average between the values from the CLS and HARPS surveys as computed by \citet{Zhu2022} and \citet{LiZhu2026}, \textbf{that is, $f_\mathrm{HJ+WG}=4.1 \pm 0.5\,\%$}; (ii) our $f_\mathrm{CJ}$ is also fully consistent (well within $1\sigma$) with the weighted average of the CLS and HARPS values from \citet{LiZhu2026}, that is, $f_\mathrm{CJ}=9.9 \pm 1.0\,\%$. It is lower than the one derived from the AAT survey ($\sim 17\,\%$) by \citet{Wittenmyer2020}, but becomes practically equal to the latter when computing the completenesses homogeneously ($f_\mathrm{CJ, AAT}=10.5^{+2.6}_{-1.8}\,\%$; B25)\footnote{This difference in $f_\mathrm{CJ}$ is also due, at least in part, to some inconsistencies we noted in the completenesses computed for the AAT surveys \citep{Wittenmyer2024}: in particular, for some stars, for a fixed orbital period of the simulated giant planet, an increase in planet mass does not lead to the expected increase in the recovery rate.}.

\subsubsection{Semimajor axis distribution}
\label{ssec:sma}

\begin{figure*}[!ht]
  \centering
  \includegraphics[width=1\textwidth]{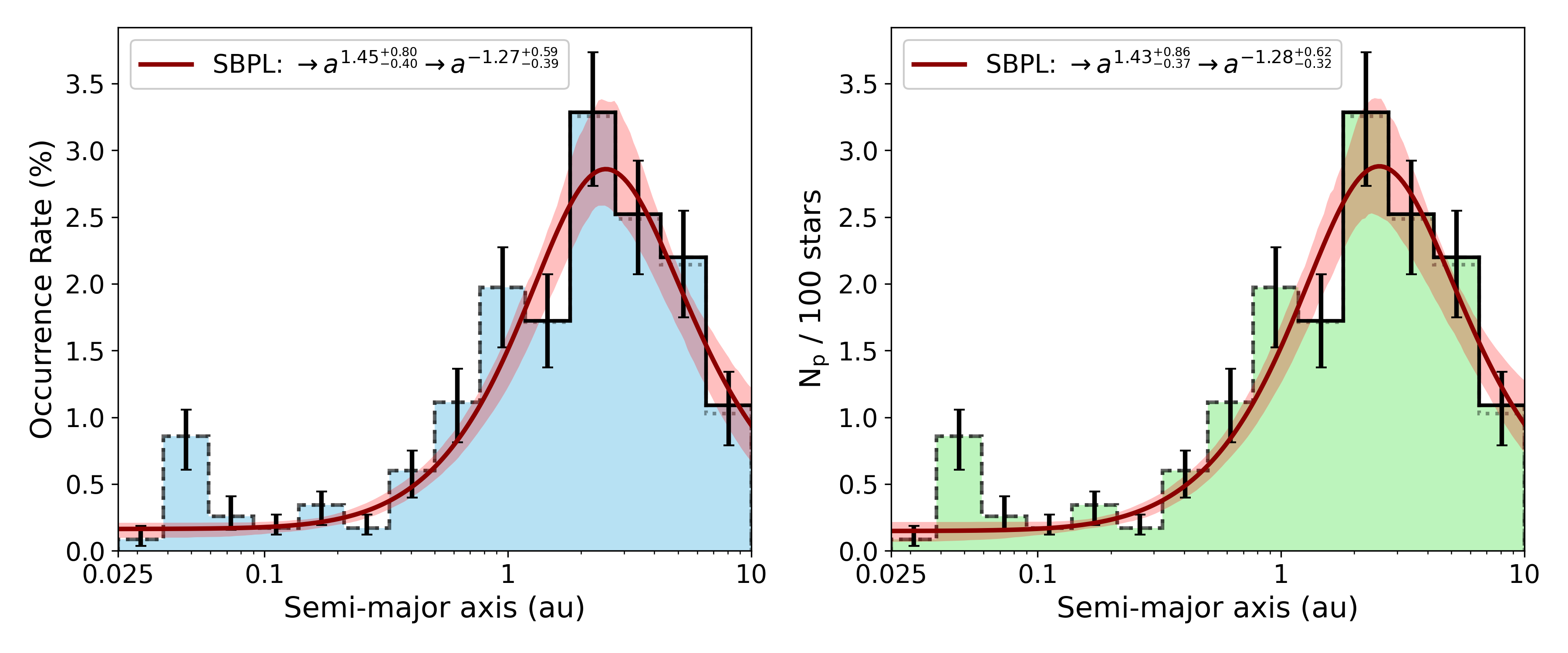}
  \includegraphics[width=0.96\textwidth]{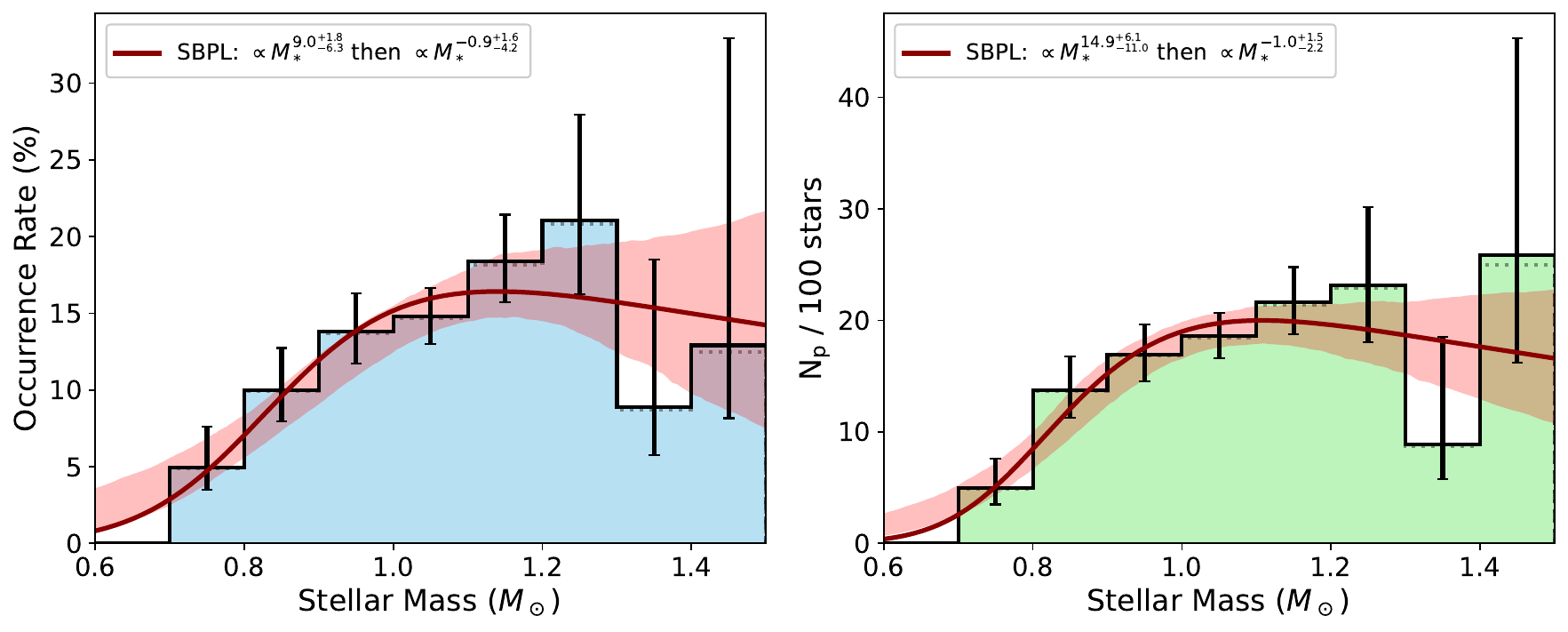}
  \caption{Occurrence rate (left) and number of GPls per 100 survey stars (right) as functions of the orbital semimajor axis (top panels) and stellar mass (bottom panels). The values (with $1\sigma$ binomial error bars) are shown as filled histograms where they are corrected for completeness (e.g. $1$--$10\,\mathrm{au}$), and dashed otherwise (e.g. $a < 1\,\mathrm{au}$). The uncorrected raw counts are overlaid as dotted lines. The solid red curves represent the MAP solutions of the models, with shaded regions enclosing the $1\sigma$ credible intervals.}
  \label{fig:sma_stmass}
\end{figure*}

Figure~\ref{fig:sma_stmass} shows $f$ and $\eta$ as a function of orbital semimajor axis. To accurately capture the demographics across the entire orbital range, we applied a modified broken power-law model explicitly designed to accommodate an initial constant plateau followed by a characteristic turnover. Applying this Bayesian model to the occurrence rates, the fit recovers a flat, near-zero baseline for close-in orbits ($a \lesssim 0.1\,\mathrm{au}$). We note that while this baseline slightly underpredicts the specific fluctuations of the innermost bins, particularly the peak at $\sim0.05\,\mathrm{au}$ (corresponding to the so-called hot-Jupiter pile-up; \citealt{Udry2003}), capturing the exact fine structure of this region is challenging due to the scarcity of detections and the correspondingly large statistical uncertainties. Nevertheless, this flat approximation effectively reflects the overall severe depletion of HJs in our sample. 

Outward of this inner plateau, the frequency of GPls rises steeply towards the CJ regime with a power-law index of $\alpha_1 = 1.45_{-0.40}^{+0.80}$. After reaching a distinct global maximum at $2.60^{+0.41}_{-0.35}\,\mathrm{au}$, the distribution turns over and decays with an index of $\alpha_2 = -1.27_{-0.39}^{+0.59}$. The demographic trend is statistically consistent when fitting the number of planets per 100 stars, yielding rising and decaying indices of $\alpha_1 = 1.43^{+0.86}_{-0.37}$ and $\alpha_2 = -1.28^{+0.62}_{-0.32}$, respectively, with a maximum at $2.45^{+0.36}_{-0.33}\,\mathrm{au}$. 

A direct comparison with \citet{Fulton2021} is complicated by their inclusion of lower-mass planets, down to $M_p\simeq0.1\,M_{\rm Jup}$. We recover a comparable $\eta$ distribution, compared to their ``super-Jovian'' ($M_p\gtrsim1\,M_{\mathrm{Jup}}$) scenario of Fig.~5, when using the same number of bins. However, such coarse binning washes out finer structures in the distribution, including the hot-Jupiter pile-up and the sharp decline beyond $\sim5$ au, which become apparent in our analysis thanks to the larger sample size and the finer binning it allows.

\subsubsection{Dependence on stellar mass}
\label{ssec:stmass}

Figure~\ref{fig:sma_stmass} shows how $f$ and $\eta$ vary with stellar mass in the range $0.6$--$1.5\,M_\odot$. For the occurrence rate, the SBPL best fit suggests a steep initial rise, although the exact power-law index remains poorly constrained due to the broad posterior distributions, followed by a gentle decline or plateau at higher masses ($\propto M_\star^{9.0_{-6.3}^{+1.8}}$ then $\propto M_\star^{-0.9_{-4.2}^{+1.6}}$). Similarly, the number of planets per 100 stars exhibits a sharp, albeit highly uncertain, initial increase that subsequently flattens ($\propto M_\star^{14.9_{-11.0}^{+6.1}}$ then $\propto M_\star^{-1.0_{-2.2}^{+1.5}}$).

The steep positive trend for $M_\star \lesssim 1.0$--$1.1\,M_\odot$ is consistent with the increase in GPl occurrence with stellar mass found in both solar-type (e.g., \citealt{Johnson2010, Fulton2021}) and giant stars (e.g., \citealt{Jones2016, Wolthoff2022}). 
The modeled occurrence rate peaks at $\sim 16\%$ around $1.1\,M_\odot$, with individual bins reaching up to $\sim 18$--$21\%$ in the $1.1$--$1.3\,M_\odot$ range. Interestingly, while the fraction of stars hosting at least one GPl appears to decrease for $M_\star > 1.3\,M_\odot$ (dropping to $\sim 13\%$ in the widest mass bin, despite large error bars), the number of planets per 100 stars remains high ($\sim 25$ in the same bin). This tentative divergence hints towards the fact that while massive stars in our sample are somewhat less likely to host GPls overall, the systems that do form them tend to have a higher multiplicity. Another possible explanation is that the detection of GPls becomes increasingly challenging around higher-mass stars because of their spectral characteristics and the greater difficulty of extracting precise RVs (see, e.g., \citealt{Borgniet2017}), effects that might not be fully accounted for in the estimated completenesses. The scatter in individual bins remains large, reflecting both the limited number of stars at the extremes of the mass range and the broad distribution of stellar masses in the sample.

At the lowest-mass end ($0.6$--$0.7\,M_\odot$), the estimated rate tends to zero owing to the absence of confirmed GPls around the lowest-mass K dwarfs in the sample. Our fit returns $f \lesssim 5\,\%$ at $1\sigma$, which is consistent with the results from the CARMENES survey, reporting $f=3\pm1\%$ for GPls around M dwarfs (Table 5 of \citealt{Ribas2023}). The adjacent bin ($0.7$--$0.8\,M_\odot$) also shows a comparatively low rate ($\sim5\%$), which robustly aligns with the general consensus of a significantly lower giant-planet frequency around less massive host stars due to the lower initial solid inventory in their protoplanetary disks \citep{Johnson2010}.

\subsubsection{Dependence on stellar metallicity}
\label{ssec:met}

\begin{figure*}[!ht]
  \centering
  \includegraphics[width=1\textwidth]{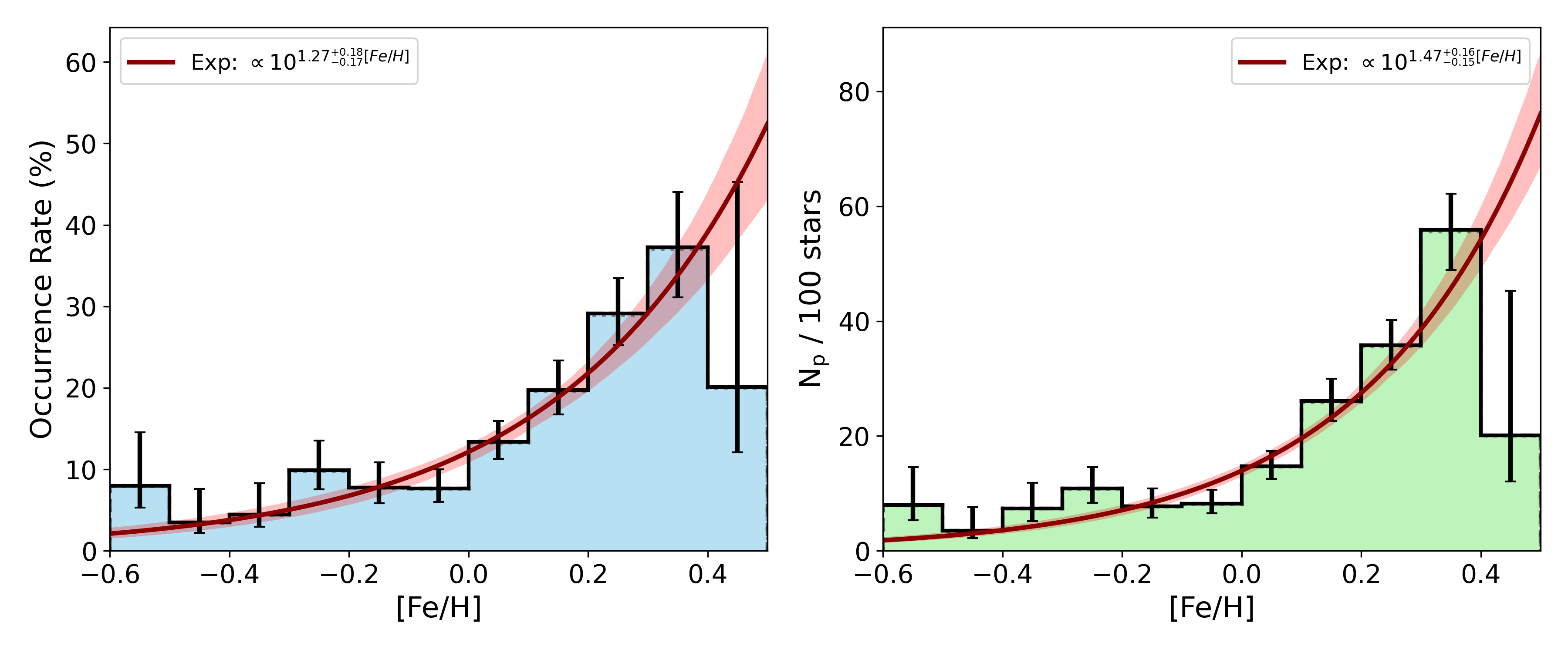}
  \includegraphics[width=1\textwidth]{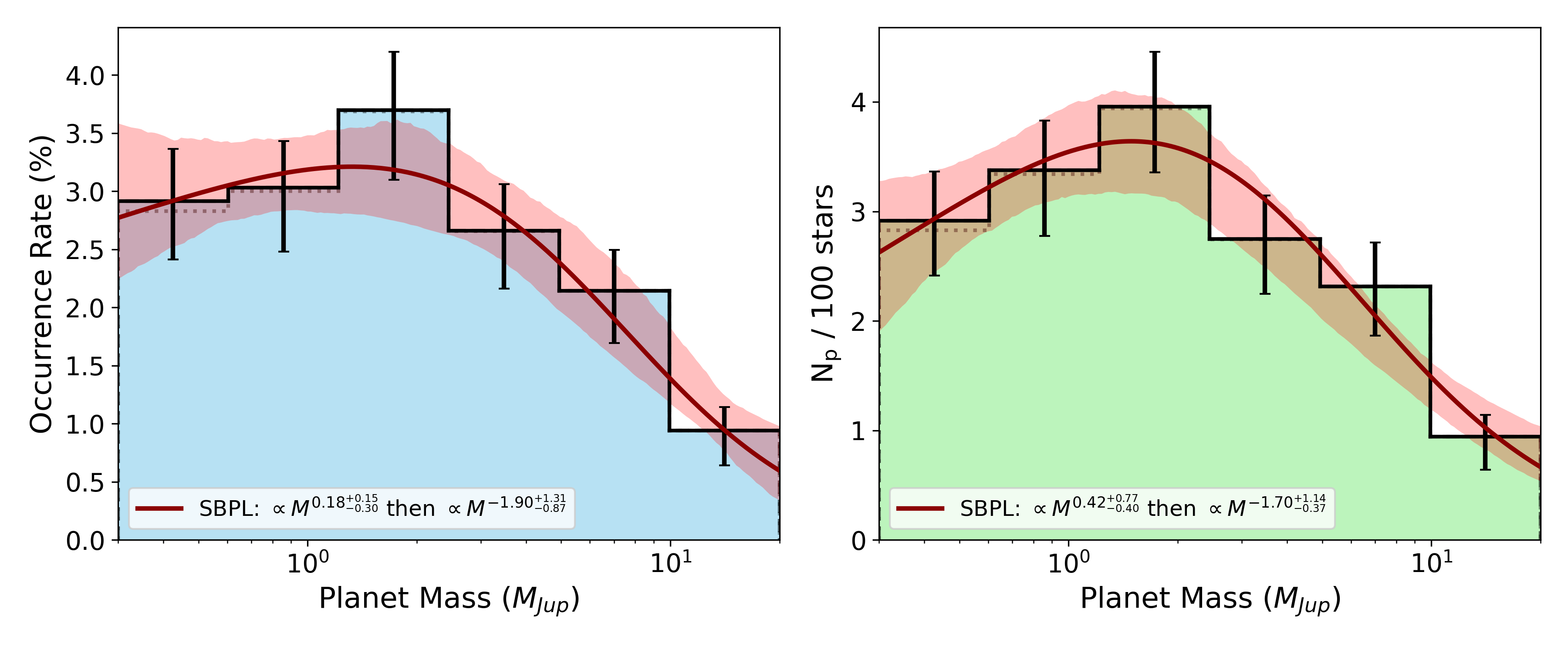}
  \caption{Occurrence rate (left) and number of GPls per 100 survey stars (right) as functions of the stellar metallicity distribution (top panels) and planet mass ($M_p\,\sin{i}$) distribution (bottom panels). Completeness-corrected values (with $1\sigma$ binomial error bars) are shown as filled histograms. Their top edges are solid where the completeness is directly evaluated (e.g. $1$--$10\,\mathrm{au}$), and dashed in the extrapolated inner regions (e.g. $a < 1\,\mathrm{au}$). The uncorrected raw counts are overlaid as dotted lines. The solid red curves represent the MAP solutions of the models, with shaded regions enclosing the $1\sigma$ credible intervals.}
  \label{fig:stfeh_pmass}
\end{figure*}

Figure~\ref{fig:stfeh_pmass} shows the dependence of giant-planet occurrence on stellar metallicity (i.e., $[\mathrm{Fe/H}]$). A strong positive correlation is evident in both panels. The best-fit exponential slopes are $\beta_f = 1.27_{-0.17}^{+0.18}$ and $\beta_{\eta} = 1.47_{-0.15}^{+0.16}$. Indeed, the high-metallicity bins between $+0.2$ and $+0.4\,\mathrm{dex}$ show occurrence rates reaching $\sim 30$--$38\%$, substantially higher than the $\sim 3$--$12\%$ baseline observed at sub-solar metallicities. The apparent drop in the highest metallicity bin ($[\mathrm{Fe/H}] > 0.4$) is statistically unconstrained ($N_\star = 1$) and should be attributed to the rarity of extremely metal-rich stars in the solar neighborhood rather than a physical decline in planet formation efficiency.

This result confirms the well-known GP-metallicity correlation first quantified by \citet{Santos2004} and \citet{Fischer2005}, then confirmed by late works (e.g., \citealt{Johnson2010, Sousa2011, Mortier2013}). In particular, \citet{Johnson2010} found $\eta \propto 10^{1.2\pm0.2[\mathrm{Fe/H}]}$, that is, with a $\beta_{\eta}$ slightly lower than ours -- likely due to the inclusion of a small fraction of M dwarfs in their sample -- but still consistent with it within the uncertainties.
\citet{Fischer2005} found $f \propto 10^{2[\mathrm{Fe/H}]}$. Our shallower slope ($\beta_f$) compared to \citet{Fischer2005} likely reflects the inclusion of a much broader parameter space, particularly the extension to very wide-separation CJs ($a > 3\,\mathrm{au}$) and a wider diversity of stellar hosts in our sample (e.g., a wider metallicity range), where the more pronounced metallicity dependence observed for inner GPls may be partially diluted.

While the exponential fit effectively captures the strong dependence on stellar metallicity, an inspection of the data hints at a low, persistent baseline of GPls extending into the sub-solar regime ($\mathrm{[Fe/H]} < 0\,\mathrm{dex}$). This behavior is physically intriguing because standard core accretion models struggle to assemble massive cores efficiently in metal-poor disks ($\mathrm{[Fe/H]} < -0.3\,\mathrm{dex}$, e.g. \citealt{Xenos2025}) due to the scarcity of solid building blocks. Consequently, this residual population observed might be supplemented by disk gravitational instability, a rapid formation pathway that does not require a high initial dust-to-gas ratio (see, e.g., \citealt{Boss1996,Nguyen2025}). 

To investigate whether the most massive GPls preferentially form this way, we analyzed the high-mass tail of our sample. A conservative cut at $M_p > 10\,M_\mathrm{Jup}$ left too few detections for a robust statistical analysis. Lowering the threshold to $M_p > 5\,M_\mathrm{Jup}$ reveals a qualitative positive trend between occurrence rate and metallicity (Fig.\,\ref{fig:5jupiter_mass}). Large scatter and small-number statistics prevent us from confidently constraining the exact functional form of this correlation. Nonetheless, the absence of a flat distribution indicates that even companions in the $5$--$20\,M_\mathrm{Jup}$ regime are preferentially found around metal-rich stars, suggesting that core accretion remains a dominant pathway even in the GPl high-mass tail.

\subsection{Occurrence rates with bivariate dependencies}
\label{ssec:bivariate}

To fully leverage the statistical power of our sample and avoid the loss of information intrinsic to binning procedures, we performed rigorous unbinned Bayesian analyses to disentangle the potentially intertwined effects of stellar properties and orbital parameters on GPl demographics.

\subsubsection{Stellar mass and metallicity}\label{sec:metallicity}

We first evaluated the joint dependence of GPl occurrence on host star mass ($M_\star$) and iron abundance ($\mathrm{[Fe/H]}$), following the empirical framework originally proposed by \citet{Johnson2010} and \citet{Mortier2013}. We modeled the occurrence rate $f$ as:

\begin{equation}
    f(M_\star, \mathrm{[Fe/H]}) = f_0 \left(\frac{M_\star}{M_\odot}\right)^\alpha 10^{\,\beta\,\mathrm{[Fe/H]}},
\label{eq:johnson_bivariate}
\end{equation}

\noindent where $f_0$ is the baseline occurrence rate for a solar-twin star ($1\,M_\odot$, $\mathrm{[Fe/H]} = 0.0$), $\alpha$ is the power-law index for the stellar mass dependence, and $\beta$ governs the exponential scaling with metallicity. The likelihood of observing the actual number of detected planets around each star was modeled using a Poisson distribution. The expected rate was calculated using Eq.~\ref{eq:johnson_bivariate} evaluated at the star's unique $M_\star$ and $\mathrm{[Fe/H]}$, and weighted by the individual stellar completeness averaged over the GPl parameter space.

Our \texttt{dynesty} runs tightly constrain the MAP estimates as follows: $\log_{10} f_0 = -0.84 \pm 0.04$ (corresponding to $f_0 = 14.5_{-1.3}^{+1.4}\%$), $\alpha = 1.47 \pm 0.49$, and $\beta = 1.35_{-0.16}^{+0.17}$. The baseline occurrence rate indicates that a strictly solar-type star in our sample hosts a GPl with a probability of $\sim 14.5\%$. The strong, positive power-law index for stellar mass confirms that GPl frequency rises steeply around more massive hosts. Concurrently, the exponential dependence on metallicity is robustly recovered. 

Crucially, the 2D joint posterior distributions exhibit no significant covariance between $\alpha$ and $\beta$ (Fig.~\ref{fig:2D_mass_met}), proving that stellar mass and metallicity act as two fundamentally independent physical drivers. These findings strongly support the core accretion paradigm \citep{Pollack1996}: a higher initial inventory of solid material (traced by both $\mathrm{[Fe/H]}$ and $M_\star$), and a more massive protoplanetary disk (traced by $M_\star$) accelerate the assembly of a critical core and its gas accretion, before the primordial disk gas dissipates.

To rigorously test the universality of these formation drivers, we performed an additional analysis by artificially splitting the planetary sample into two distinct orbital regimes: HJs+WJs ($a < 1\,\mathrm{au}$) and CJs ($1 \leq a < 10\,\mathrm{au}$). For each sub-population, we independently evaluated the stellar mass index and the metallicity index. The results are shown in Fig.~\ref{fig:bivariate_split}. The stellar mass dependence remains universally consistent: the index for the inner planets ($\alpha = 1.68_{-1.04}^{+0.78}$) is statistically indistinguishable from that of the CJs ($\alpha = 1.46_{-0.65}^{+0.48}$). This confirms that a massive initial protoplanetary disk is equally beneficial for forming gas giants, regardless of their final orbital destination (see, e.g., \citealt{Savvidou2023}). Conversely, the metallicity index exhibits a steeper dependence for the inner population ($\beta = 1.76_{-0.33}^{+0.34}$) compared to the outer CJs ($\beta = 1.21_{-0.17}^{+0.19}$). While this difference represents a mild tension ($\sim 1.4\sigma$) rather than a definitive statistical discrepancy, 
if confirmed with higher significance by future works, it may basically indicate two scenarios: (i) a certain fraction of the cores that form in the outer regions of dust-rich protoplanetary disks undergo a relatively slow accretion while migrating inward ($\sim1$~au) through the disk (e.g., \citealt{Bitsch2015, Johansen2019}); (ii) multiple GPls that form more frequently in metal-rich environments experience stronger dynamical interactions after the disk dissipation, pushing one or more GPls inward (e.g., \citealt{Chatterjee2008, Wu&Lithwick2011}).

\begin{figure}[!h]
    \centering
    \includegraphics[width=\columnwidth]{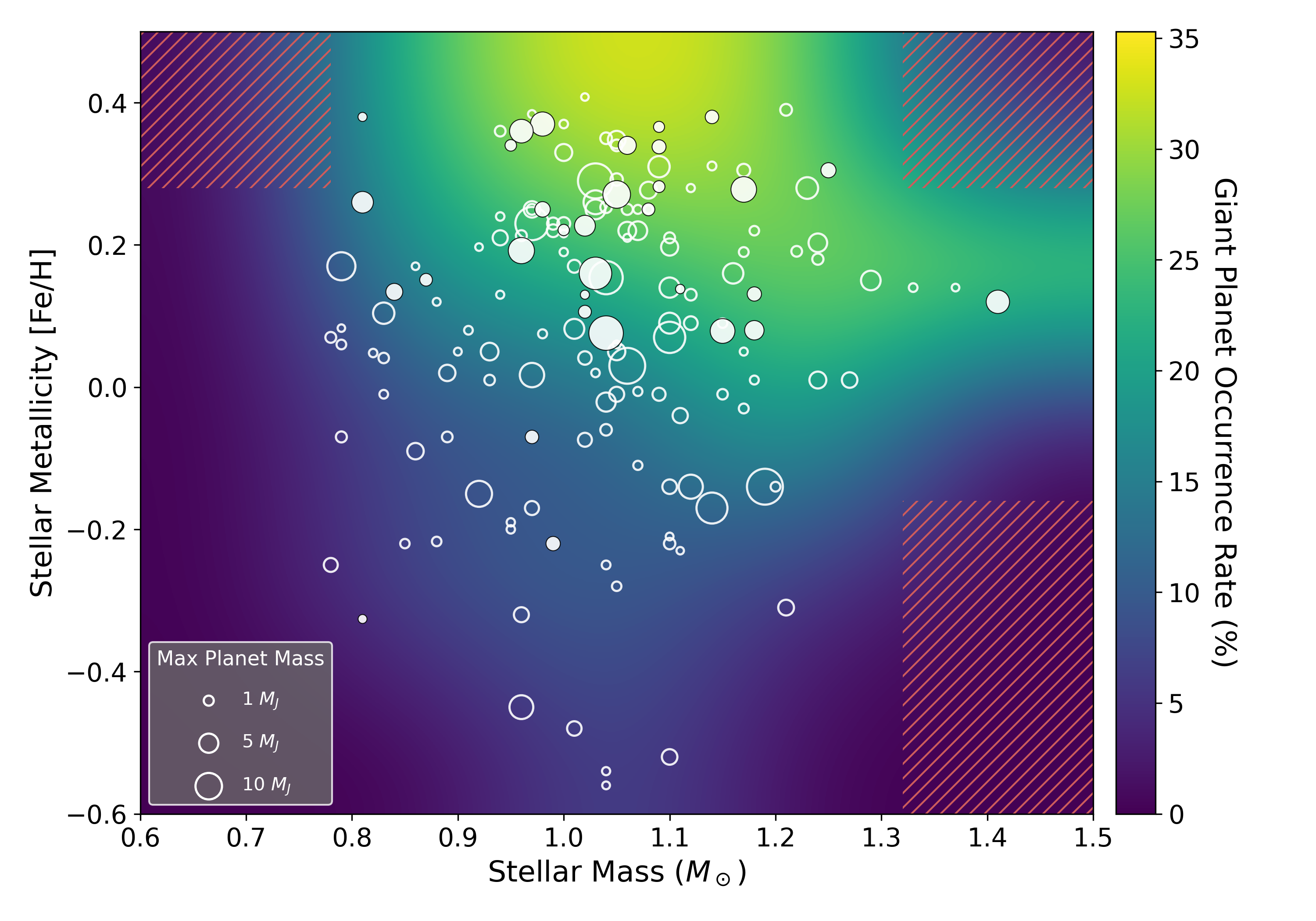}
    \caption{2D map of the GPl occurrence rate as a function of stellar mass and metallicity. The background color gradient reflects the local occurrence rate (in percentage), smoothed using a bicubic interpolation. White open (full) circles denote the location of isolated (multiple) GPl hosts, while their size is proportional to the most massive planet in the system. Regions hatched with red diagonal lines indicate sparse stellar sampling ($N_\star \le 5$), where the calculated occurrence rate is subject to small-number statistics and is thus unconstrained.}
    \label{fig:2d_occurrence}
\end{figure}

Finally, we mapped the planetary occurrence rate across the 2D parameter space (Fig.~\ref{fig:2d_occurrence}). The resulting density map reveals that the occurrence rate is predominantly modulated by stellar metallicity, peaking robustly (up to $\sim 30-35\%$) in the super-solar regime ($\mathrm{[Fe/H]} \gtrsim 0.1\,\mathrm{dex}$) and sharply dropping toward zero for metal-poor stars. Stellar mass plays an important role; a distinct secondary gradient emerges along the horizontal axis within the well-sampled intermediate metallicity range (roughly $-0.1$ to $0.3\,\mathrm{dex}$), as the occurrence rate noticeably increases toward higher stellar masses ($1.2$--$1.5\,M_\odot$). The most massive planets also appear to cluster at super-solar mass and, to a lesser extent, super-solar metallicity. These morphological features agree with the theoretical expectation that more massive stars host proportionally more massive protoplanetary disks; consequently, they can provide a sufficient absolute mass of solid building blocks to allow core formation that trigger runaway gas accretion even without significant metal enrichment.

\subsubsection{Orbital separation and metallicity}\label{sec:semimajor_met}
In the previous section, the likelihood for the fit was naturally evaluated on a star-by-star basis because stellar mass and metallicity are intrinsic properties of every surveyed target, regardless of whether they actually host a planet. However, uncovering whether planet occurrence varies spatially requires modeling the orbital separation ($a$), which is an attribute of the detected planet. Since stars without planets lack an orbital coordinate, we extended our framework into a spatial Poisson Point Process, which mathematically decouples the coordinates of the detected events (the planets) from the underlying surveyed space (the stars), evaluating the exact coordinates of each planet while globally penalizing the expected occurrence rate against the observational completeness of the entire stellar sample (see, e.g., \citealt{Foreman2014}). We modeled the instantaneous spatial occurrence rate density as a function of the orbital distance and the host star metallicity:

\begin{equation}
    \frac{\mathrm{d}^2 f}{\mathrm{d}\ln a\,\mathrm{d}\mathrm{[Fe/H]}} \propto f_0 \cdot a^{\gamma} \cdot 10^{\,\beta\,\mathrm{[Fe/H]}},
\end{equation}

\noindent where $\gamma$ measures the power-law spatial distribution of planets between $0.01$ and $10\,\mathrm{au}$.

The posterior samples (Fig.~\ref{fig:2D_semimajor_met}) yield an integrated baseline rate for a solar-metallicity star of $f_0=14.8\pm1.4\%$ ($\log_{10} f_0 = -0.83 \pm 0.04$), in agreement with the occurrence rate at average solar mass and metallicity from Table\,\ref{tab:categories} ($13.2\pm1.0$). The spatial index is sharply constrained at $\gamma = -0.56^{+0.05}_{-0.04}$. Because this model evaluates the linear spatial density ($\mathrm{d}f/\mathrm{d}a \propto a^{-0.56}$), it translates to a strictly increasing occurrence rate in logarithmic orbital space ($\mathrm{d}f/\mathrm{d}\ln a \propto a^{+0.43}$). By employing a single power law, this parameter captures the broad, net positive gradient from the severely depleted inner regions out to the heavily populated Cold Jupiter regime, effectively averaging over the localized turnover explicitly resolved by our earlier 1D broken power-law model.

Remarkably, the metallicity scaling index from this independent Point Process fit is $\beta = 1.42^{+0.17}_{-0.15}$, fully consistent with the value derived from the stellar mass analysis ($\beta = 1.35_{-0.16}^{+0.17}$). The absence of any significant degeneracy between the orbital location and the host metallicity (as shown by the nearly orthogonal confidence ellipses in Fig.~\ref{fig:2D_semimajor_met}) suggests that the planet-metallicity correlation is a universal signature of the formation process itself.

\subsection{Planet-mass distribution}
\label{ssec:mass}

Figure~\ref{fig:stfeh_pmass} shows $f$ and $\eta$ as a function of planet mass within the range $\sim0.3$--$20\,M_\mathrm{Jup}$. The mass function is evaluated using the SBPL framework, which captures a broad plateau at intermediate GPl masses followed by a steep decline. The best-fit asymptotic power-law indices before and after the break (at $\sim1.7\,M_\mathrm{Jup}$) are:

\begin{equation}
  \frac{\mathrm{d}f}{\mathrm{d}\log M_p} \propto M_p^{0.18_{-0.30}^{+0.15}} \;\text{then}\; M_p^{-1.90_{-0.87}^{+1.31}}
\end{equation}
\begin{equation}
  \frac{d\eta}{\mathrm{d}\log M_p} \propto M_p^{0.42_{-0.40}^{+0.77}} \;\text{then}\; M_p^{-1.70_{-0.37}^{+1.14}}
\end{equation}

Applying the fit to the occurrence rates, we find that the pre-break distribution is remarkably shallow. Because the rising index $\alpha_1 = 0.18_{-0.30}^{+0.15}$ is statistically consistent with zero, it suggests a nearly uniform distribution in logarithmic mass for planets up to $\sim 1.5\,M_\mathrm{Jup}$. 

Unlike a universally declining distribution, the occurrence rate in our sample maintains this robust plateau, reaching its absolute maximum of $\approx 3.7\%$ in the bin spanning roughly $1.3$--$2.5\,M_\mathrm{Jup}$. Beyond this threshold, the frequency plummets. This steep decay ($\alpha_2 = -1.90_{-0.87}^{+1.31}$) toward higher masses reflects the relative rarity of very massive gas giants ($M_p \gtrsim 3\,M_\mathrm{Jup}$) and is in excellent qualitative agreement with the mass function measured by \citet{Fulton2021} for planets within $1$--$5\,\mathrm{au}$, who similarly reported a severe fall-off for masses above $\sim 3\,M_\mathrm{Jup}$.

We further investigated the dependence of planet mass on host star mass and metallicity (Fig.~\ref{fig:planet_mass_corr}), finding a marginally significant positive correlation between planet mass and stellar mass (Spearman $r = 0.14$, $p = 0.059$). A very similar correlation is also seen between the total planet mass (for multiple systems) and the stellar mass, given the relatively low number of multiple systems in the sample. This trend can be understood in light of the fact that the higher the stellar mass, the greater the gas budget the planet can accrete. Alternatively, it is consistent with planet formation models where the GPl gas accretion rate is limited by the disk accretion rate (e.g., \citealt{Savvidou2023}), which in turn is proportional to the stellar mass (e.g., \citealt{Manara2023}).
In contrast, planet mass shows no statistically significant correlation with stellar metallicity (Spearman $r = 0.04$, $p = 0.61$). This result indicates that, while metallicity may be the primary driver of GPl formation, and hence occurrence (Sect.\,\ref{sec:metallicity}), it does not dictate the final accreted mass. The exception is the low-metallicity regime ($\rm [Fe/H] < -0.2$\,dex) where GPls more massive than $\sim 3\,\rm M_{Jup}$ struggle to form (Fig.~\ref{fig:planet_mass_corr}). Once a planetary embryo reaches the critical mass necessary to trigger runaway gas accretion, its final mass appears to be primarily limited by the global gas budget of the disk (traced by $M_\star$) rather than its initial solid inventory (traced by $\mathrm{[Fe/H]}$).

\subsection{Intrinsic multiplicity of giant planets}
\label{ssec:intrinsic_multiplicity}

In order to better constrain the true architectural demographics of GPl systems, we reconstructed their intrinsic multiplicity distribution. We adopted the Bayesian framework developed by \citet{Zhu2022}, which properly accounts for survey incompleteness by inverting the observed multiplicity vector ($N_j$) into the intrinsic one ($F_k$, representing the fraction of stars hosting exactly $k$ planets). For a given orbital domain, this method relies on the mean detection probability ($\bar{p}$) derived from our 2D completeness maps to compute a sensitivity matrix, which is then used to evaluate a Poisson likelihood via MCMC sampling. For the B25 sample, the mean detection probabilities for GPls ($0.3$--$20\,M_\mathrm{Jup}$) are exceptionally high ($\bar{p} \gtrsim 0.98$ for $1\,\mathrm{au}<a<10\,\mathrm{au}$). This implies that our survey is nearly complete for these objects, and the observed multiplicities are already a highly faithful representation of the intrinsic architectures. Nevertheless, we apply the full inversion framework to rigorously propagate statistical uncertainties.

\begin{figure*}[!ht]
  \centering
  \includegraphics[width=\textwidth]{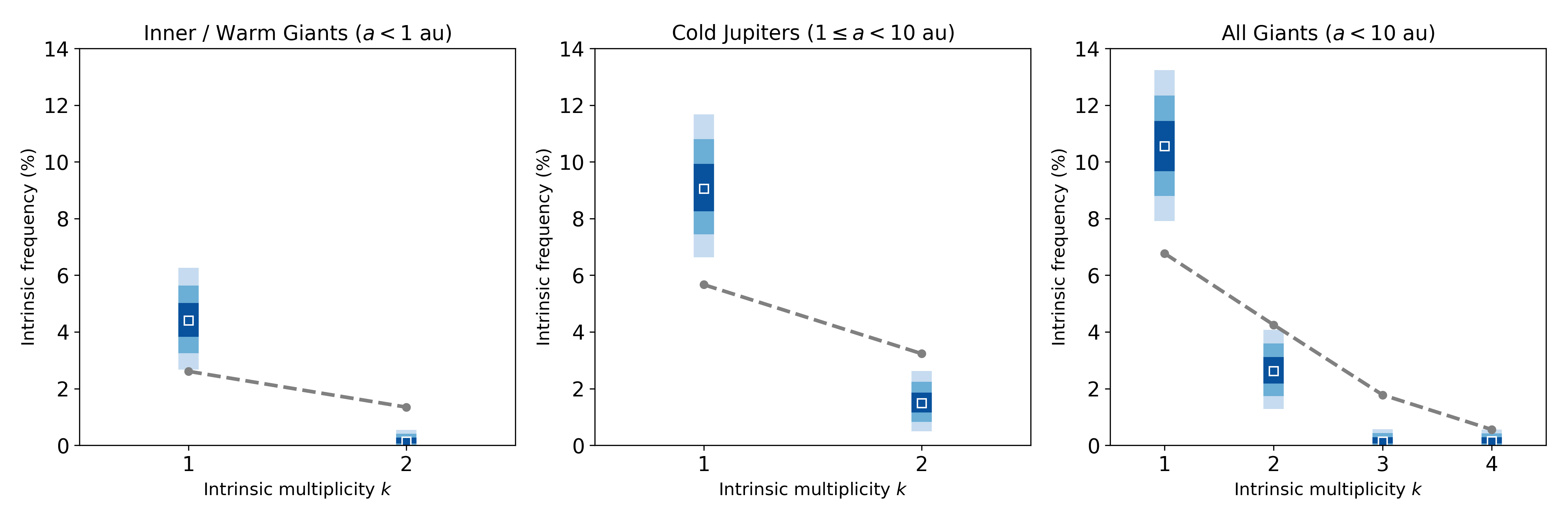}
  \caption{Intrinsic multiplicity distributions for GPls ($0.3$--$20\,M_\mathrm{Jup}$) across three orbital regimes: Hot/Warm Giants (left), Cold Jupiters (middle), and All Giants (right). The dark blue squares represent the median intrinsic frequencies of systems with $k$ planets ($F_k$), derived via MCMC following the framework of \citet{Zhu2022}. The shaded blue bars indicate the $1\sigma$, $2\sigma$, and $3\sigma$ credible intervals of the posterior distributions. The dashed gray lines (and circles) trace the scaled Poisson distribution based on the average multiplicity of each respective population.
  }
  \label{fig:zhu_multiplicity}
\end{figure*}

We performed this analysis across three distinct orbital regimes: HJs+WJs ($a < 1\,\mathrm{au}$), CJs ($1 \leq a < 10\,\mathrm{au}$), and the combined giant population ($a < 10\,\mathrm{au}$). The resulting posterior distributions for $F_k$ are presented in Fig.~\ref{fig:zhu_multiplicity}. For the Inner/Warm regime, the multiplicity is heavily dominated by single-giant systems ($k=1$), with a negligible fraction of stars hosting multiple close-in giants. This is consistent with either scattering scenarios that typically deliver a single GPl to the inner disk while destabilizing or ejecting its siblings, or disk-driven migration usually bringing only one GPl in the innermost orbits within the disk lifetime. In the Cold regime, the overall frequency of GPl systems is significantly higher. However, a crucial dynamical signature emerges when comparing the derived intrinsic fractions to a theoretical Poisson distribution (dashed gray lines in Fig.~\ref{fig:zhu_multiplicity}). The Poisson distribution represents a ``null hypothesis'' in which planets form and remain in a purely stochastic, uncorrelated manner. Our results show a clear deviation from this purely random architecture: there is a pronounced excess of single-planet systems ($k=1$) compared to the Poisson expectation.

Our analysis reveals that $4.6\%_{-0.6}^{+0.6}$, $10.6\%_{-0.9}^{+0.9}$, and $13.6\%_{-1.0}^{+1.0}$ of solar-type stars host at least one GPl in the HJ/WJ, CJ, and overall ($a < 10\,\mathrm{au}$) regimes, respectively, with populations strongly dominated by single-planet architectures ($4.4\%_{-0.6}^{+0.6}$, $9.1\%_{-0.8}^{+0.9}$, and $10.6\%_{-0.9}^{+0.9}$) rather than two-planet configurations ($0.1\%_{-0.1}^{+0.1}$, $1.4\%_{-0.3}^{+0.4}$, and $2.6\%_{-0.4}^{+0.5}$), yielding average system multiplicities of $1.03_{-0.02}^{+0.03}$, $1.13_{-0.03}^{+0.03}$, and $1.25_{-0.04}^{+0.04}$, respectively. Such values are consistent with those retrieved in \citealt{LiZhu2026}, using the HARPS sample together with the ``less biased'' CLS one (their Tables\,2 and 5), within 0.4, 1.1, and 1.5\,$\sigma$. Our resulting fractions of systems hosting multiple GPls are $\sim4.3\%$, $\sim14.2\%$, and $\sim22.1\%$ for the three regimes. These are lower than the outer-companion fractions reported by previous studies, including $51\pm10\%$ for HJ systems \citep{Knutson2014}, and $75.1^{+4.4}_{-5.9}\%$, $48.8^{+9.4}_{-9.5}\%$, and $53.7^{+7.3}_{-8.2}\%$ for systems hosting inner HJs, WJs, and CJs, respectively \citep{Bryan2016}. However, while our work and that of \citet{LiZhu2026} are based on  confirmed giant planets with orbital separations up to 10\,au, those from \citet{Knutson2014} and \citet{Bryan2016} also rely on RV long-term trends, which may be due to giant planets in wider orbits as well as more massive objects such as brown dwarfs or low-mass stellar companions. Moreover, including RV long-term trends of unknown origin in the computation of GPl frequencies may yield overestimated rates (cf. Sect.~5 in \citealt{Bonomo2023}).
Our and \citet{LiZhu2026} multiplicity rates appear to be lower than those from \citealt{Zink2023}, who inferred $1.3^{+1.0}_{-0.6}$ and $1.0\pm0.3$ outer GPls per HJ and WJ+CJ system. However, even these estimates are not directly comparable, as \citet{Zink2023} used higher upper limits for both the mass ($30\,M_{\rm Jup}$) and the orbital separation ($25$\,au) of their GPl sample. 

The overabundance of single, isolated CJs strongly corroborates the dynamical picture outlined in Sect.~\ref{ssec:mult_ecc}. It suggests that while protoplanetary disks may frequently spawn multiple giant embryos, subsequent late-stage dynamical instabilities, such as planet-planet scattering, act to efficiently clear these systems \citep{Bitsch2020,Bitsch2023}. The chaotic ejection of companions naturally skews the final demographic distribution toward single, often eccentric survivors, inflating the $k=1$ fraction well beyond what a peaceful, uncorrelated formation process would predict.

\subsection{Eccentricity and system architectures}
\label{ssec:mult_ecc}

In this section, we investigate the relationship between system architecture (i.e., single vs. multiple GPs) and orbital eccentricities. Unlike the occurrence rates presented earlier, the statistics discussed here reflect the observed distributions without completeness corrections; we therefore restrict our analysis to 179 GPls with statistically significant eccentricities for $e>0.2$ ($e > 3\sigma_e$) or quasi-circular orbits ($e \leq 0.2$). The median stellar metallicity is $\sim0.16$ and $\sim0.13$ dex for the $e>0.2$ and $e\leq0.2$ sub-samples. Although the slightly higher metallicity of eccentric planet hosts is qualitatively consistent with the trend reported by \citet{Buchhave2018}, the difference is considerably less pronounced than their observed separation between ``Jupiter analogs'' (i.e. $0.3\,M_{\mathrm Jup}<M_p<3\,M_{\mathrm Jup}$, $e<0.25$, and $a>2\,\mathrm{au}$) and eccentric ``cool Jupiters'' ($e\geq0.25$), with mean metallicities of $\sim -0.07$ and $\sim +0.23$ dex, respectively.

\begin{figure*}[ht]
  \centering
  \includegraphics[width=0.95\textwidth]{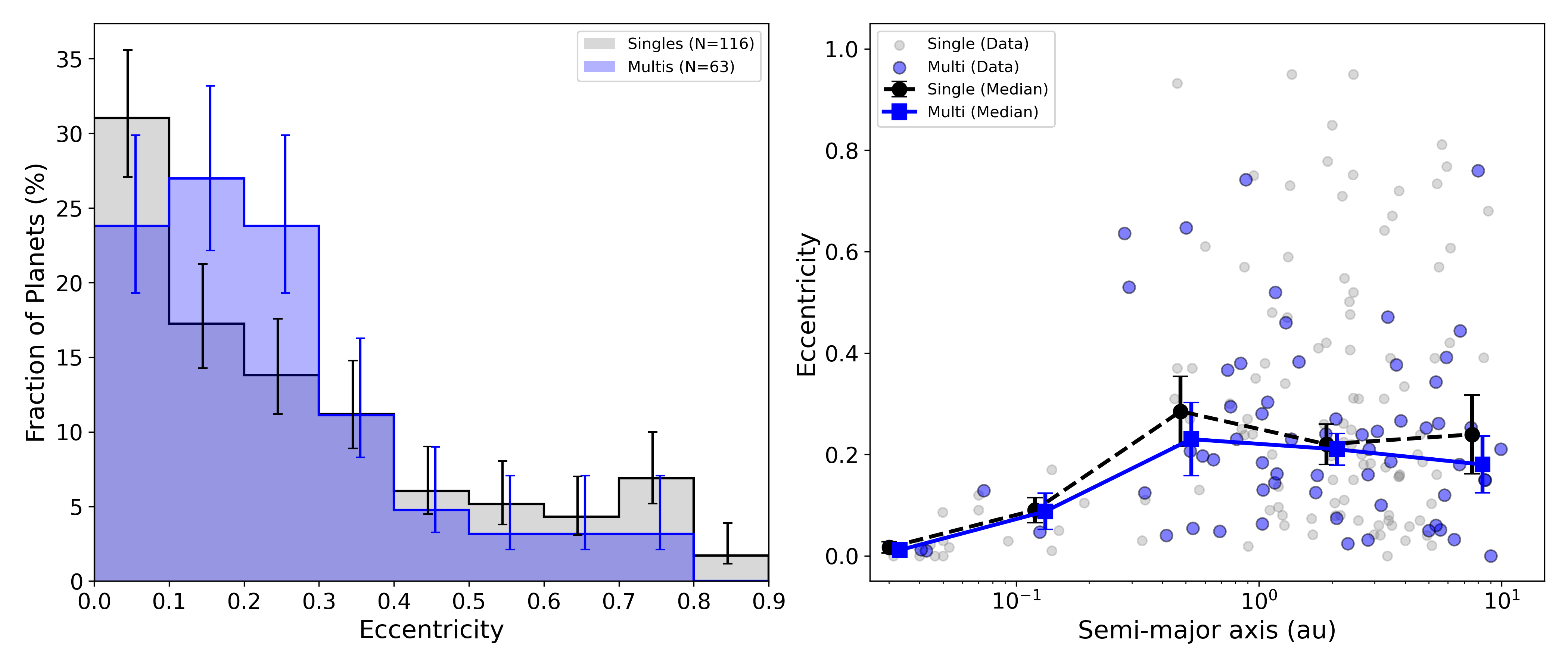}
    \caption{\emph{Left:} Observed eccentricity distribution (fraction of planets) for GPls in single-giant systems (grey) and multiple-giant systems (blue). Error bars represent $1\sigma$ binomial uncertainties. \emph{Right:} Orbital eccentricity vs. orbital period. Grey and blue shaded circles represent individual planets in single and multiple architectures, respectively. The black dashed line (circles) and solid blue line (squares) trace the binned median eccentricities for the two populations, with error bars indicating the standard error of the median.}
  \label{fig:mult_ecc}
\end{figure*}

Figure~\ref{fig:mult_ecc} compares the observed eccentricity distributions for planets in single-giant systems (116 planets) and multiple-giant systems (63 planets). Both populations share a common peak at low-to-moderate eccentricities ($e \sim 0.1$--$0.3$) and exhibit broadly similar overall shapes. However, a subtle divergence appears in the tails of the distributions, with the single-planet population exhibiting a sparse but extended tail reaching highly eccentric orbits ($e > 0.6$). To capture the underlying dynamical trends as a function of semi-major axis, we compute the binned median eccentricities for single giants (black dashed line) and multiple giants (blue solid line). At close-in orbits ($a \lesssim 0.1\,\mathrm{au}$), eccentricities are uniformly low, an effect driven by tidal circularization (e.g., \citealt{Matsumura2010, Bonomo2017, Dawson2018}). At wider separations ($a \gtrsim 0.5\,\mathrm{au}$), the median eccentricities of both populations rise to dynamically warmer values ($e \sim 0.20$--$0.25$), but remain remarkably consistent with each other.

These findings can be placed in the context of previous studies comparing the eccentricity distributions of single and multiple giant planets. \citet{Rosenthal2024}, using the CLS, found similar median eccentricities for single and multiple giants ($e=0.20$ and $0.23$, respectively), but a substantially more extended high-e tail among single planets, with 90th-percentile values of 0.77 compared to 0.47 for multiple systems. A similar pattern is visible in \citet{Bryan2016}, whose eccentricity distributions show a pronounced peak at nearly circular orbits and a sparse high-e tail for apparently single planets, whereas systems with multiple planets or long-term RV trends predominantly populate intermediate eccentricities. We note, however, that their beta-distribution analysis found significantly higher eccentricities in the latter group ($>3\sigma$), highlighting that multiple systems are not necessarily dynamically colder, but rather tend to lack the most extreme eccentricities. Our results are broadly consistent with this picture: the median eccentricities are comparable between the two architectures, while the highest-eccentricity planets are exclusively found in apparently single systems.

The limited extent of the high-e tail among multiple-planet systems is consistent with the additional orbital stability constraints imposed by the presence of multiple massive companions, although moderate eccentricities can be sustained without compromising long-term stability. Conversely, the highly eccentric single giants may represent the survivors of past dynamical interactions, such as planet--planet scattering events that resulted in the ejection or engulfment of other planets \citep[e.g.,][]{Dawson2018, Rosenthal2024}. Alternatively, eccentricity excitation by distant stellar companions may also contribute to the observed high-e tail.

\begin{figure*}[!ht]
  \centering
  \includegraphics[width=0.95\textwidth]{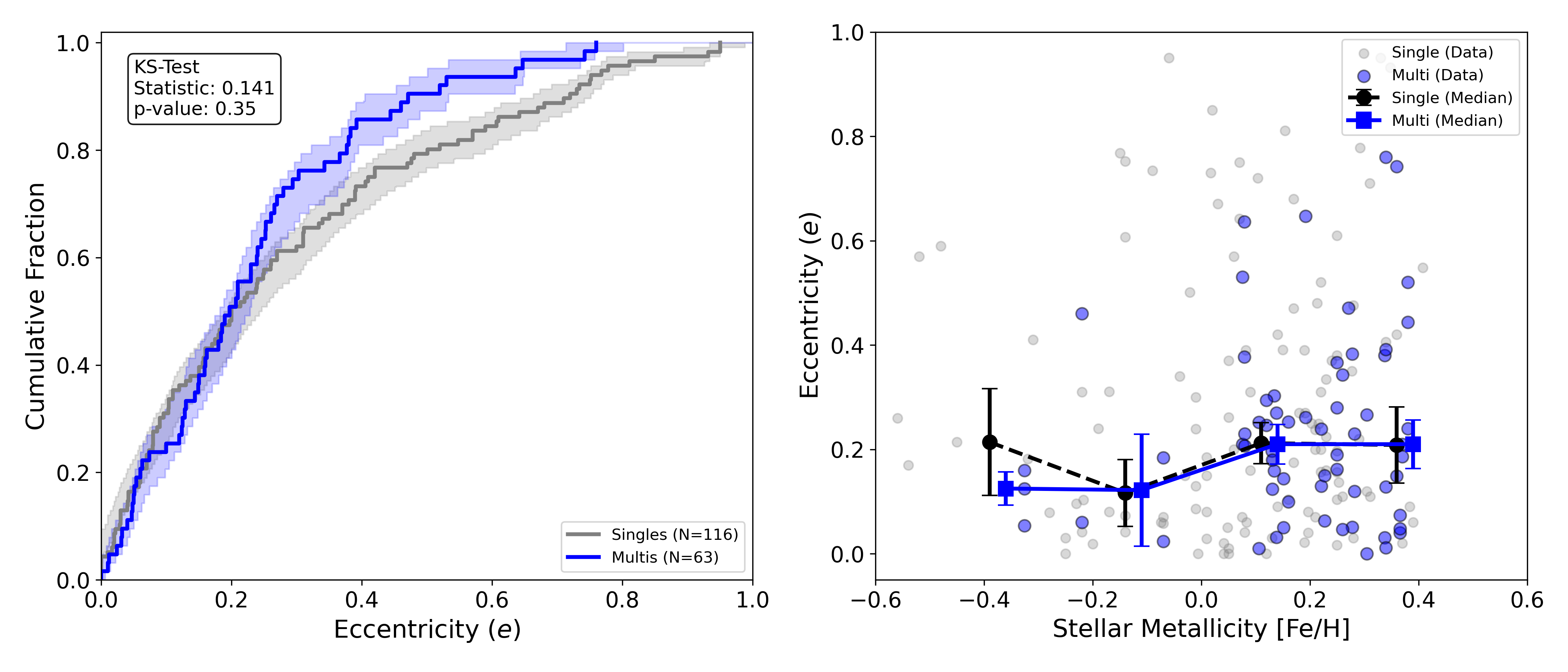}
  \caption{\emph{Left:} CDF of orbital eccentricities for GPls in single-planet systems (grey, N=116) and multi-planet systems (blue, N=63). Shaded regions represent the $1\sigma$ confidence intervals derived from 2\,000 combined bootstrap and Monte Carlo realizations, accounting for finite sample size (binomial) and individual eccentricity uncertainties. The single-giant population exhibits a pronounced high-eccentricity tail. \emph{Right:} Orbital eccentricity as a function of host star metallicity. Scatter points represent individual planets. The dashed black line (circles) and the solid blue line (squares) trace the binned median eccentricities for single and multiple systems, respectively, with error bars indicating the standard error of the median. Multi-giant systems are systematically metal-richer and dynamically cooler, whereas single-giant systems are metal-poorer and span a much wider range of eccentricities.}
  \label{fig:rosenthal_comp}
\end{figure*}

To further investigate this architectural divergence, we explore the connection between system multiplicity, orbital eccentricity, and host star metallicity. Figure~\ref{fig:rosenthal_comp} displays the cumulative distribution function (CDF) of orbital eccentricities. A two-sample Kolmogorov-Smirnov (KS) test yields a maximum deviation $D = 0.141$ with a $p$-value of $0.35$. This statistically non-significant result indicates that the bulk eccentricity distributions of the two populations are largely indistinguishable with our current sample size. Nevertheless, the distribution of eccentricities against host star metallicity reveals that our sample still reflects key aspects of the literature consensus. While the binned medians of the two populations track each other almost perfectly across all metallicities, the scatter highlights distinct underlying demographics. Multi-giant systems appear to be more clustered toward metal-rich hosts and maintain dynamically cooler architectures on average (i.e., with less extreme eccentricities). Quantitatively, the mean metallicity of the stars hosting multiple GPls in our sample remains markedly higher ($0.182\pm0.022\,\mathrm{dex}$) compared to those hosting single giants ($0.066\pm0.020\,\mathrm{dex}$), despite a large standard deviation of $\sim0.20$ for both samples.

To cleanly visualize these demographic differences on a per-system basis, we examine the normalized density distributions of host star metallicity and stellar mass for unique stellar hosts (Fig.~\ref{fig:stellar_params_hist}). The metallicity distribution for multi-giant hosts is systematically shifted and skewed toward higher [Fe/H] values compared to single-giant hosts. This distinct chemical segregation implies that while the formation of a solitary GPl can readily proceed across a wider range of disk conditions, the assembly and long-term preservation of stable multi-giant architectures heavily favor highly metal-enriched environments, consistent with the heightened efficiency of core and pebble accretion in dust-rich disks. Conversely, the normalized density distributions of stellar mass (Fig.~\ref{fig:stellar_params_hist}) are nearly identical between the two populations, with both groups clustering closely around a mean stellar mass of $1.03\,M_\odot$ for single-giant hosts and $1.04\,M_\odot$ for multi-giant hosts, indicating that the fundamental divergence between the two host populations is chemical rather than structural.

In order to verify that the observed dynamical dichotomy persists independently of the host's mass, we map orbital eccentricity directly as a function of $M_\star$ (Fig.~\ref{fig:ecc_mass}). While single giants around the lowest-mass stars in our sample ($M_\star \lesssim 0.95\,M_\odot$) exhibit a particularly pronounced excitation, their median eccentricity remains systematically elevated relative to multi-giant architectures across the entire stellar mass range. This broad persistence, combined with the matching mass distributions shown in Fig.~\ref{fig:stellar_params_hist}, largely decouples the overall dynamical dichotomy from the host star's mass, and, by extension, from mass-dependent disk dissipation timescales.

This profound link between chemistry and dynamics paints a coherent picture of GPl evolution. The larger scatter in the eccentricity distribution of the single systems indicate stronger scattering events compared to the systems with multiple observed giants. Naively, one would expect that if multiple GPls form in each system and subsequently undergo dynamical scattering after the dissipation of the gas disc, then systems hosting multiple GPls should occur at similar rates in both sub- and super-solar metallicity environments. However, the statistical analysis (see also Fig.~\ref{fig:rosenthal_comp}) shows that systems with multiple GPls are predominantly detected around stars with super-solar metallicity.

Theoretically, planet formation simulations show that stars with higher metallicity are more efficient at forming GPls (e.g. \citealt{Ida2004, Mordasini2012, Bitsch2015}), due to the larger amount of solid planetary building blocks, allowing also the formation of multiple GPls (e.g. \citealt{Bitsch2019, Matsumura2021, Emsenhuber2021}). The same simulations show that the formation efficiency of GPls in the disk decreases from the inside out. Going a step further, the formation efficiency of the first planetesimals and planetary embryos that eventually form the cores of the GPs, also decreases with orbital distance (e.g. \citealt{Voelkel2022, Andama2024}). However, \citet{Andama2024} showed that the formation of planetesimals would predominantly happen at the water ice line (see also \citealt{Drazkowska2017}), but could also extend to radially farther locations like the CO$_2$ ice line, if the metallicity is super-solar. If the planets are only able to form at a narrow disc location (e.g. at the water ice line at low metallicity), they will scatter more easily (as their distances in units of mutual Hill radii is shorter) compared to if GPls can form at multiple radially separated locations in the disc (at the water and CO$_2$ ice line in the case of high metallicity), giving an explanation why systems with multiple GPls are more likely to be observed at high metallicity.

\section{Discussion}
\label{sec:discussion}

\subsection{Comparison with the CLS}
\label{ssec:cls}

\citet{Fernandes2019} first reported an occurrence-rate distribution characterized by an enhancement at intermediate orbital separations and a decline beyond a few au. Using a sample of 719 FGKM stars, \citet{Fulton2021} independently recovered the same behavior, finding an enhanced occurrence at $\sim1$--$10\,\mathrm{au}$ relative to $<1\,\mathrm{au}$ and tentative evidence for a decline beyond $\sim3.6\,\mathrm{au}$. Both features are robustly reproduced and further extended by our analysis of the B25 sample. The semimajor axis distribution (Fig.~\ref{fig:sma_stmass}) shows a steady rising trend for $a \lesssim 1\,\mathrm{au}$, followed by a steep increase culminating in a broad peak at $a \sim 2.5\, \mathrm{au}$ before turning over. Notably, the enhancement factor between the inner region ($0.1$--$0.3\,\mathrm{au}$) and the CJ peak ($1$--$3\,\mathrm{au}$) in our sample is $\sim 10$, roughly twice as strong as the contrast reported by \citet{Fulton2021}. However, \citet{Fulton2021} included lower mass planets in their CJ sample, which makes any comparison not straightforward.

\citet{Lagrange2023} revisited the planets reported by the CORALIE-HARPS survey \citep{Mayor2011} and the CLS, arguing that the inferred radial distribution beyond $5$--$7\,\mathrm{au}$ may be biased by the limited RV temporal baselines. However, within our sample, only three planets (HD\,65216\,c, HD\,4203\,c, and HD\,92788\,c; see their Fig.\,8) are identified by \citet{Lagrange2023} as potentially affected by this issue. The remaining disputed systems are either located beyond $10\,\mathrm{au}$ or have since been confirmed by subsequent studies using additional RV measurements (e.g. HD\,196067\,b; \citealt{Delisle2025}), astrometry, or both (e.g. HD\,142022\,A\,b; \citealt{Xiao2023}). We therefore do not expect this potential bias to have a significant impact on the statistical results of our sample.

Furthermore, the shape of our planet-mass function differs from the flat distribution reported by \citet{Fulton2021} for $30$--$900\,M_\oplus$. The difference can be naturally attributed to our wider and heavier mass range: our lower bound of $90\,M_\oplus$ ($\approx 0.3\,M_\mathrm{Jup}$) misses the sub-Saturn regime, while extending up to $20\,M_\mathrm{Jup}$ allows us to clearly resolve the broad peak at $\sim 1$--$3\,M_\mathrm{Jup}$ and the subsequent steep decline characteristic of the high-mass tail (Fig.~\ref{fig:stfeh_pmass}).

Finally, our sample successfully recovers the dynamical and chemical dichotomy recently highlighted in \citet{Rosenthal2024}. In particular, we confirm that GPls in single-planet architectures exhibit a pronounced high-eccentricity tail and orbit systematically metal-poorer stars ($\overline{\mathrm{[Fe/H]}} \sim 0.07\,\mathrm{dex}$) compared to dynamically cooler multi-giant architectures ($\overline{\mathrm{[Fe/H]}} \sim 0.21\,\mathrm{dex}$).

\subsection{Caveats}
\label{ssec:caveats}

The results presented above should be interpreted in light of the following caveats. (i) The majority of our GPls (i.e. $\sim69\%$) are detected via RV alone, providing $M_p \sin i$ rather than $M_p$. We therefore report occurrence rates in terms of $M_p \sin i$, and the true mass distribution is somewhat broader than shown. For the same reason, and because the upper limit in mass is $20\,M_{\mathrm{Jup}}$, a few planets in this sample may actually be brown dwarfs. (ii) Sub-giants ($\log g < 4.1$) constitute a minor fraction ($\lesssim15\%$) of our planet-host sample; although giant-planet occurrence is known to increase with stellar evolutionary stage  \citep{Johnson2010b}, this potential bias is negligible given the dominance of main-sequence dwarfs.


\section{Conclusions}
\label{sec:conclusions}

We carried out a comprehensive census of GPls ($0.3 \leq M_p \sin i \leq 20\,M_\mathrm{Jup}$) in the 1167-star RV comparison sample of B25, extending their analysis to hot and warm Jupiters. We count 189 confirmed giants around 154 unique host stars, spanning $a \sim 0.03$--$10\,\mathrm{au}$. In particular:

\begin{enumerate}

  \item The completeness-corrected occurrence rates (number of planets per 100 stars) are 
        $f_\mathrm{HJ} = 1.29^{+0.28}_{-0.39}\%$ ($\eta_\mathrm{HJ} = 1.29\pm0.33$), 
        $f_\mathrm{WJ} = 3.17^{+0.46}_{-0.57}\%$ ($\eta_\mathrm{WJ} = 3.26\pm0.53$), and 
        $f_\mathrm{CJ} = 10.28^{+0.85}_{-0.93}\%$ ($\eta_\mathrm{CJ} = 11.6\pm1.0$), 
        in excellent agreement with the most recent literature estimates from RV campaigns (e.g., \citealt{Wittenmyer2020}, B25, \citealt{LiZhu2026}).

  \item The semimajor axis distribution rises steeply inward of the water-ice line for Solar-type stars ($\propto a^{1.5}$), culminating in a distinct peak around $a \sim 2.5\,\mathrm{au}$, and turning over at wider separations ($\propto a^{-1.3}$). The occurrence enhancement between the inner region ($0.1$--$0.3\,\mathrm{au}$) and the CJ peak ($1$--$3\,\mathrm{au}$) is $\sim 10$.

  \item Giant-planet occurrence rises strongly with stellar metallicity 
        ($\propto 10^{1.3\,[\mathrm{Fe/H}]}$), remaining relatively low at sub-solar metallicities and surging to $\sim 30$--$40\%$ for $[\mathrm{Fe/H}] \gtrsim 0.2\,\mathrm{dex}$. Regarding stellar mass, the occurrence rate exhibits a steep initial rise ($\propto M_\star^{9}$) peaking around $1.1$--$1.3\,M_\odot$ before gently declining ($\propto M_\star^{-0.9}$) or reaching a plateau. Crucially, a 2D parameter space mapping reveals that stellar metallicity acts as the primary bottleneck for planet occurrence, while stellar mass plays a modulating role. Conversely, the final accreted planet mass (and total system mass) correlates positively with stellar mass but shows no statistical dependence on metallicity, with the exception of the low-metallicity regime ($\rm [Fe/H] < -0.2$\,dex). This observation physically decouples the formation trigger (availability of solid building blocks) from the final runaway gas accretion phase (disk gas reservoir).

  \item The planet-mass function, modeled as a SBPL, exhibits a broad peak at intermediate giant masses ($\sim 1$--$2.5\,M_\mathrm{Jup}$) before declining steeply towards higher masses ($\propto M_p^{0.18}$ then $\propto M_p^{-1.9}$), reflecting the rarity of very massive companions.

    \item Single- and multiple-giant systems exhibit broadly similar eccentricity distributions, with comparable median values over most of the probed orbital range. Their main difference lies in the high-eccentricity tail, which is populated exclusively by single-planet systems, while multiple systems lack the most extreme orbits, possibly reflecting dynamical-stability constraints. At wide separations ($a \gtrsim 1,\mathrm{au}$), single giants show somewhat higher median eccentricities ($e \sim 0.35$--$0.40$) than those in multiple systems ($e \sim 0.20$--$0.25$), although the overall difference is only marginally supported by a two-sample KS-test ($p \sim 0.08$).

  \item Finally, we reconstructed the intrinsic multiplicity distribution of GPl systems to test their architectural demographics against a purely stochastic formation model. While CJs exhibit a higher overall system frequency compared to close-in giants, their distribution significantly deviates from a random (Poisson) expectation. Specifically, we find a pronounced overabundance of single-planet systems. This demographic excess of isolated giants provides an independent, statistical line of evidence for the planet-planet scattering scenario, perfectly complementing the dynamical signatures observed in the eccentricity dichotomy.
  %

\end{enumerate}

Looking ahead, the synergy between this legacy RV census and forthcoming space-based missions will be transformative. The astrometric data from the \textit{Gaia} mission will unleash a revolution in the characterisation of long-period GPls by measuring their true masses (breaking the RV $\sin i$ degeneracy) and revealing the mutual inclinations of multi-planet systems. Concurrently, the PLATO mission will deliver precise ages and radii for transiting giants via asteroseismology, allowing us to map these occurrence rates across the evolutionary history of the host stars and fully reconstruct the timeline of GPl formation and migration, at least for HJs and WJs.

\begin{acknowledgements}
We are grateful to the anonymous referee for their insightful comments, which have helped improve the clarity of the manuscript. 
We acknowledge financial support from the INAF Large Grant 2023
\textit{EXODEMO} and from the European Union -- Next Generation EU
RRF M4C2 1.1 PRIN MUR 2022 project 20229R43BH. 
This research has made use of the NASA Exoplanet Archive, which is
operated by the California Institute of Technology under contract
with the National Aeronautics and Space Administration under the
Exoplanet Exploration Program. 
This research has also made use of the Hypatia Catalog Database
\citep{Hinkel2014}.
\end{acknowledgements}

\bibliographystyle{aa}
\bibliography{main}

\begin{appendix}

\onecolumn

\section{Additional figures}

\begin{figure}[!ht]
  \centering
  \includegraphics[width=0.85\textwidth]{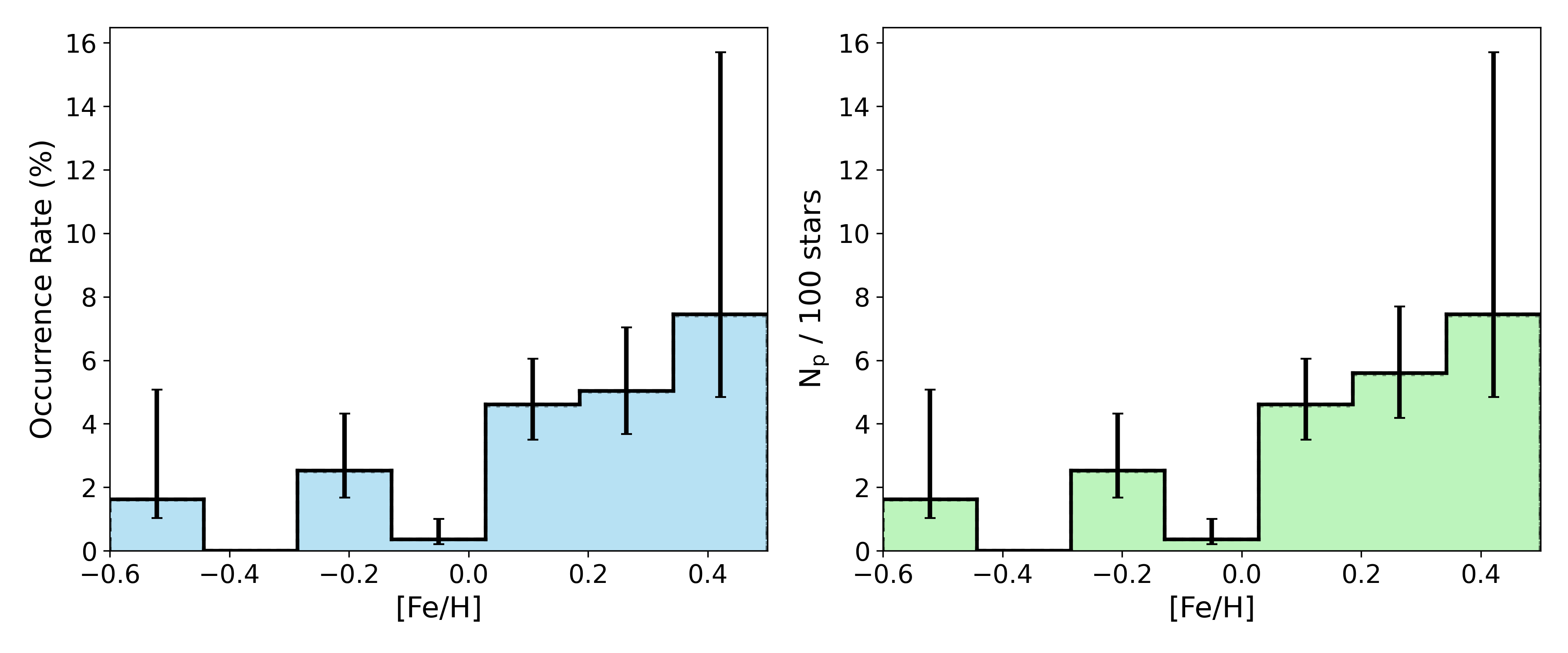}
    \caption{Occurrence rate (left) and number of GPls per 100 survey stars (right) as functions of the stellar metallicity distribution only for planets with $M>5\,M_{\mathrm{Jup}}$.}
  \label{fig:5jupiter_mass}
\end{figure}

\begin{figure}[!ht]
  \centering
  \includegraphics[width=0.5\textwidth]{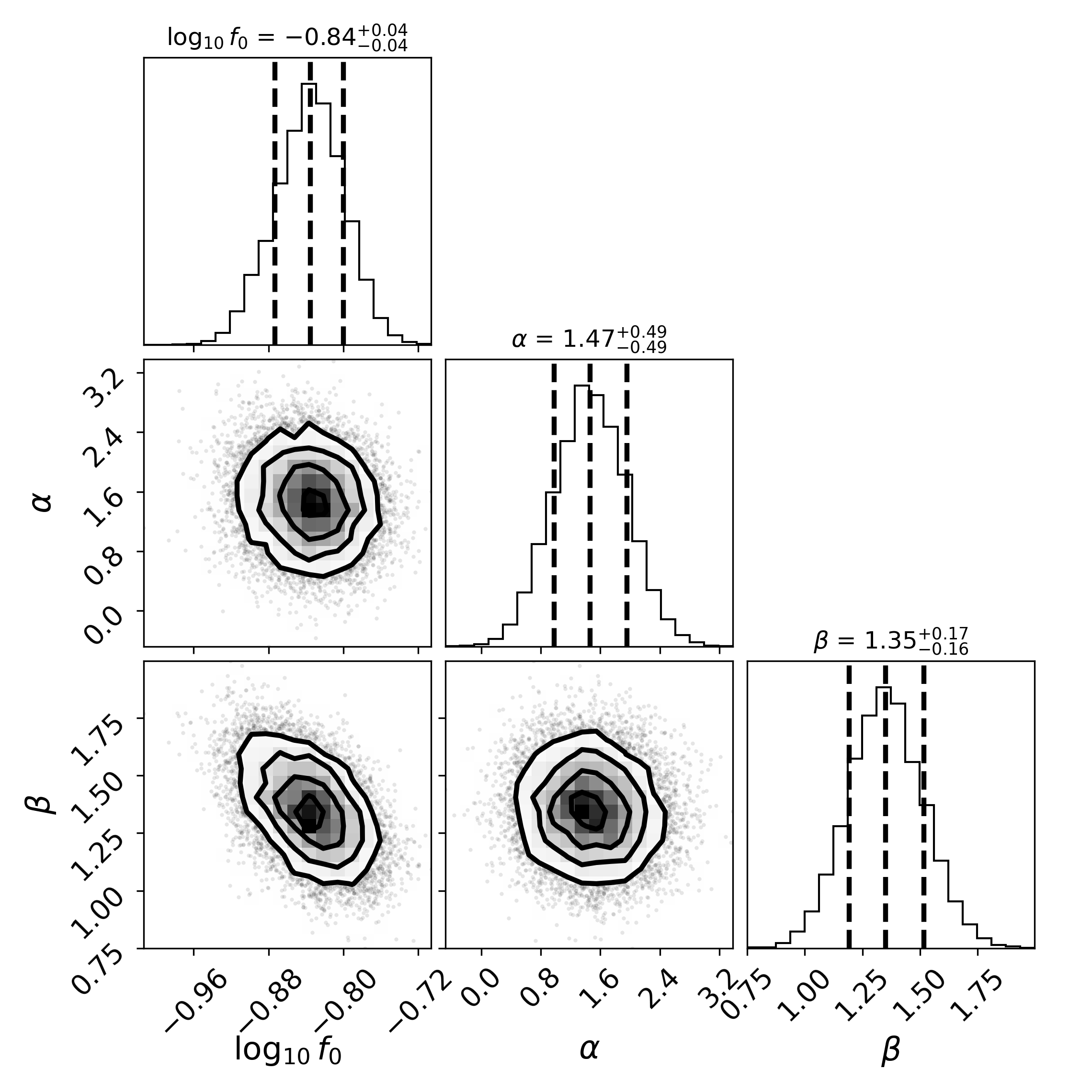}
    \caption{Corner plot showing the posterior probability distributions for the 2D demographic model as a joint function of stellar mass and metallicity. The model is parameterized by the baseline occurrence rate $\log_{10} f_0$, the stellar mass power-law index $\alpha$, and the metallicity exponential index $\beta$. The 2D contour plots represent the $1\sigma$, $2\sigma$, and $3\sigma$ credible regions, illustrating the covariances between parameters. The diagonal panels display the marginalized 1D distributions, with vertical dashed lines indicating the 16th, 50th (median), and 84th percentiles. The MAP estimates and their associated $1\sigma$ uncertainties are reported above each column.}
  \label{fig:2D_mass_met}
\end{figure}

\begin{figure}[!ht]
  \centering
  \includegraphics[width=0.85\textwidth]{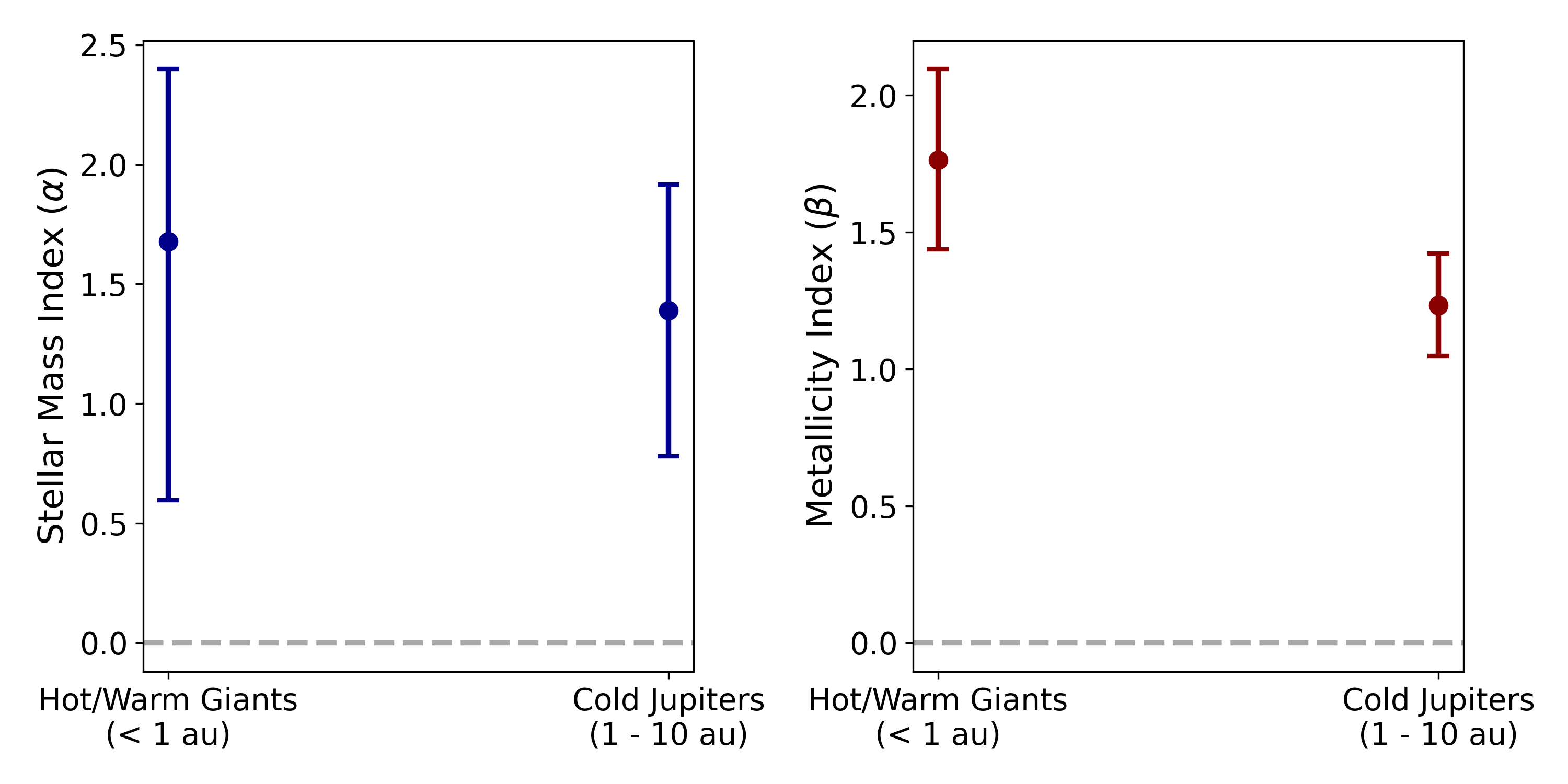}
  \caption{Comparison of the stellar mass index ($\alpha$, left) and the metallicity index ($\beta$, right) derived from the bivariate demographic models, evaluated independently for Hot/Warm Giants ($a < 1\,\mathrm{au}$) and CJs ($1 \leq a < 10\,\mathrm{au}$). Filled circles represent the MAP estimates, while error bars denote the $1\sigma$ credible intervals from the marginalized posterior distributions. The dashed horizontal lines mark the zero-dependence threshold. Both formation drivers remain statistically consistent across the two distinct orbital regimes.}
  \label{fig:bivariate_split}
\end{figure}

\begin{figure}[!ht]
  \centering
  \includegraphics[width=0.5\textwidth]{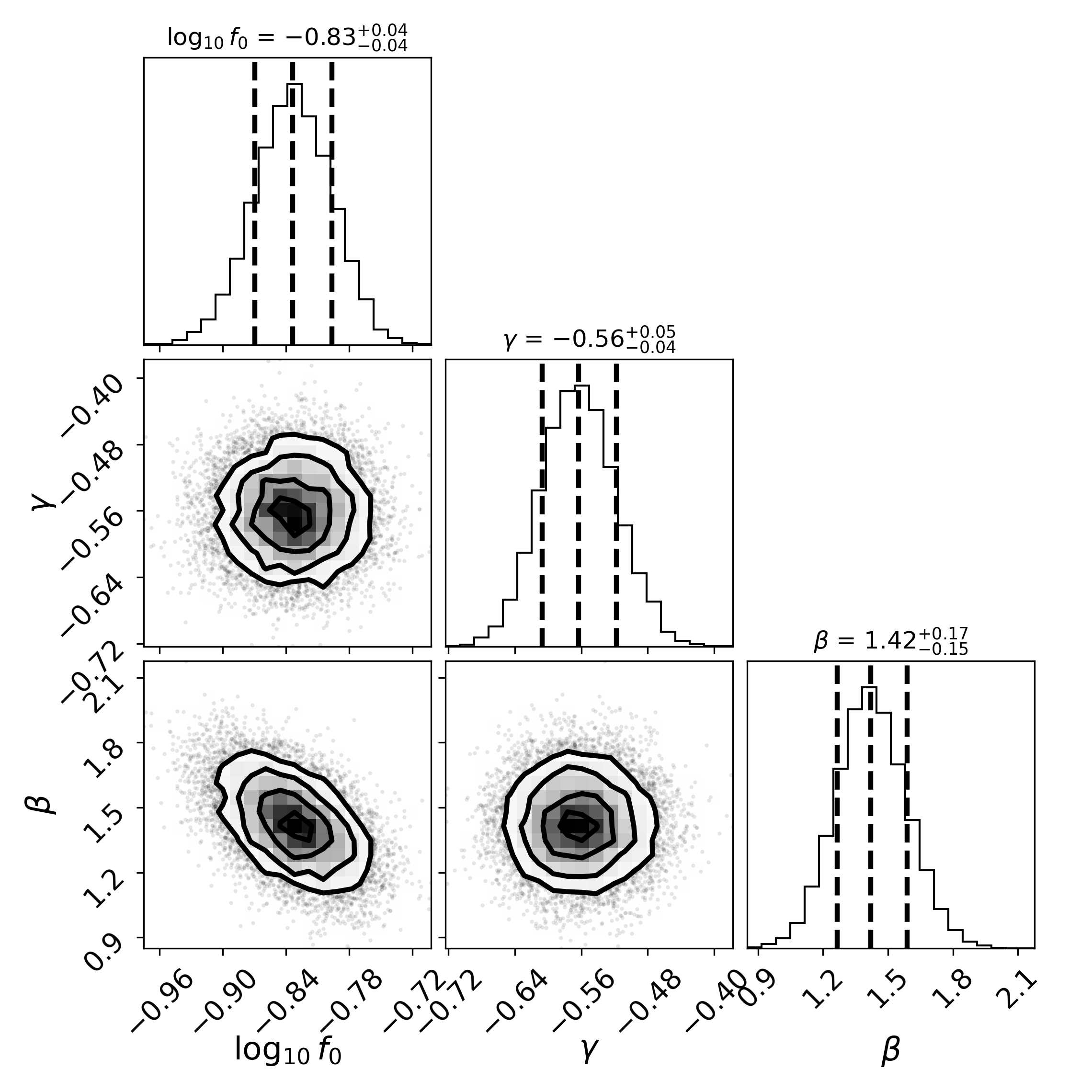}
    \caption{Corner plot showing the posterior probability distributions for the 2D demographic model as a joint function of orbital semi-major axis and stellar metallicity (Sect.\,\ref{sec:semimajor_met}). The model is parameterized by the baseline occurrence rate $\log_{10} f_0$, the planets spatial distribution power-law index $\alpha$, and the metallicity exponential index $\beta$. The 2D contour plots represent the $1\sigma$, $2\sigma$, and $3\sigma$ credible regions, illustrating the covariances between parameters. The diagonal panels display the marginalized 1D distributions, with vertical dashed lines indicating the 16th, 50th (median), and 84th percentiles. The MAP estimates and their associated $1\sigma$ uncertainties are reported above each column.}
  \label{fig:2D_semimajor_met}
\end{figure}

\begin{figure*}[!ht]
    \centering
    \includegraphics[width=\textwidth]{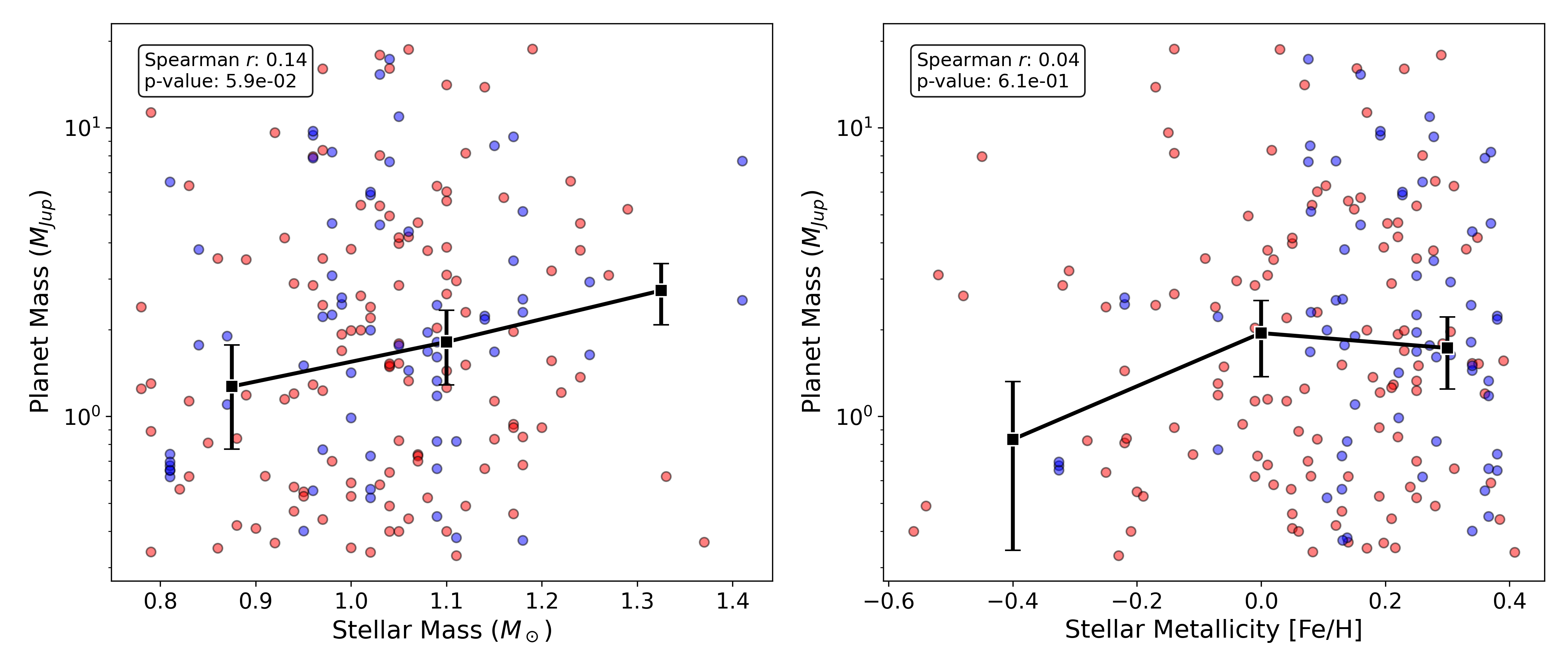}
    \caption{Planet mass as a function of host star mass (left panel) and stellar metallicity (right panel). Red and blue circles represent, respectively, isolated and multiple giant systems, while black squares with error bars represent the binned median planet mass within each bin. The upper left box in each panel reports the Spearman rank correlation coefficient ($r$) and its associated $p$-value.}
    \label{fig:planet_mass_corr}
\end{figure*}

\begin{figure}[!h]
    \centering
    \includegraphics[width=\textwidth]{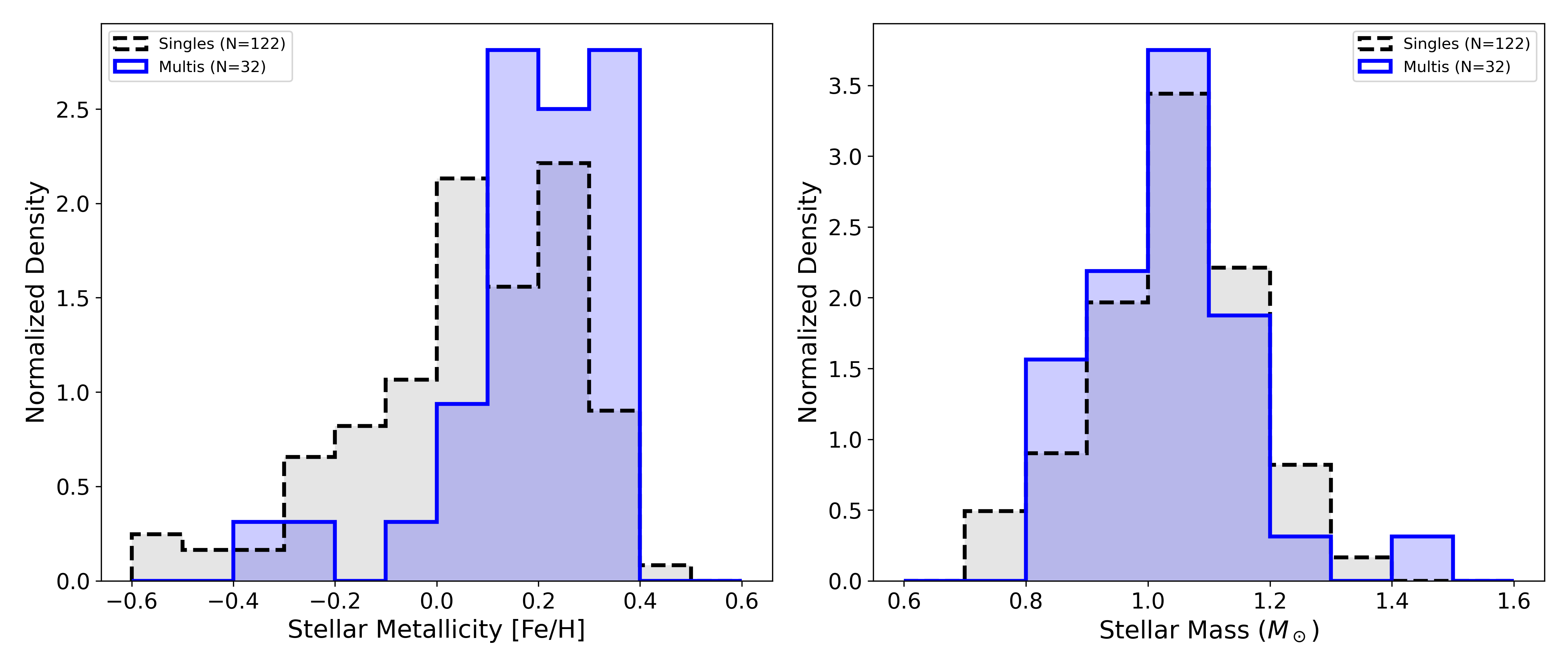}
    \caption{Normalized density distributions of stellar metallicity (left panel) and stellar mass (right panel) for unique host stars in our sample. The population is divided into stars hosting a single GPl (black dashed lines and gray shading) and those hosting multiple GPls (blue solid lines and blue shading). While the stellar mass distributions are practically indistinguishable (indicating that host mass does not introduce a demographic bias in determining the final architecture), the metallicity distribution of multi-giant hosts is systematically skewed toward higher $\mathrm{[Fe/H]}$ values. This distinct chemical segregation suggests that exceptionally metal-rich disks are a prerequisite for the efficient formation and long-term dynamical stability of multi-giant systems.
    }
    \label{fig:stellar_params_hist}
\end{figure}

\begin{figure}[!ht]
  \centering
  \includegraphics[width=0.7\textwidth]{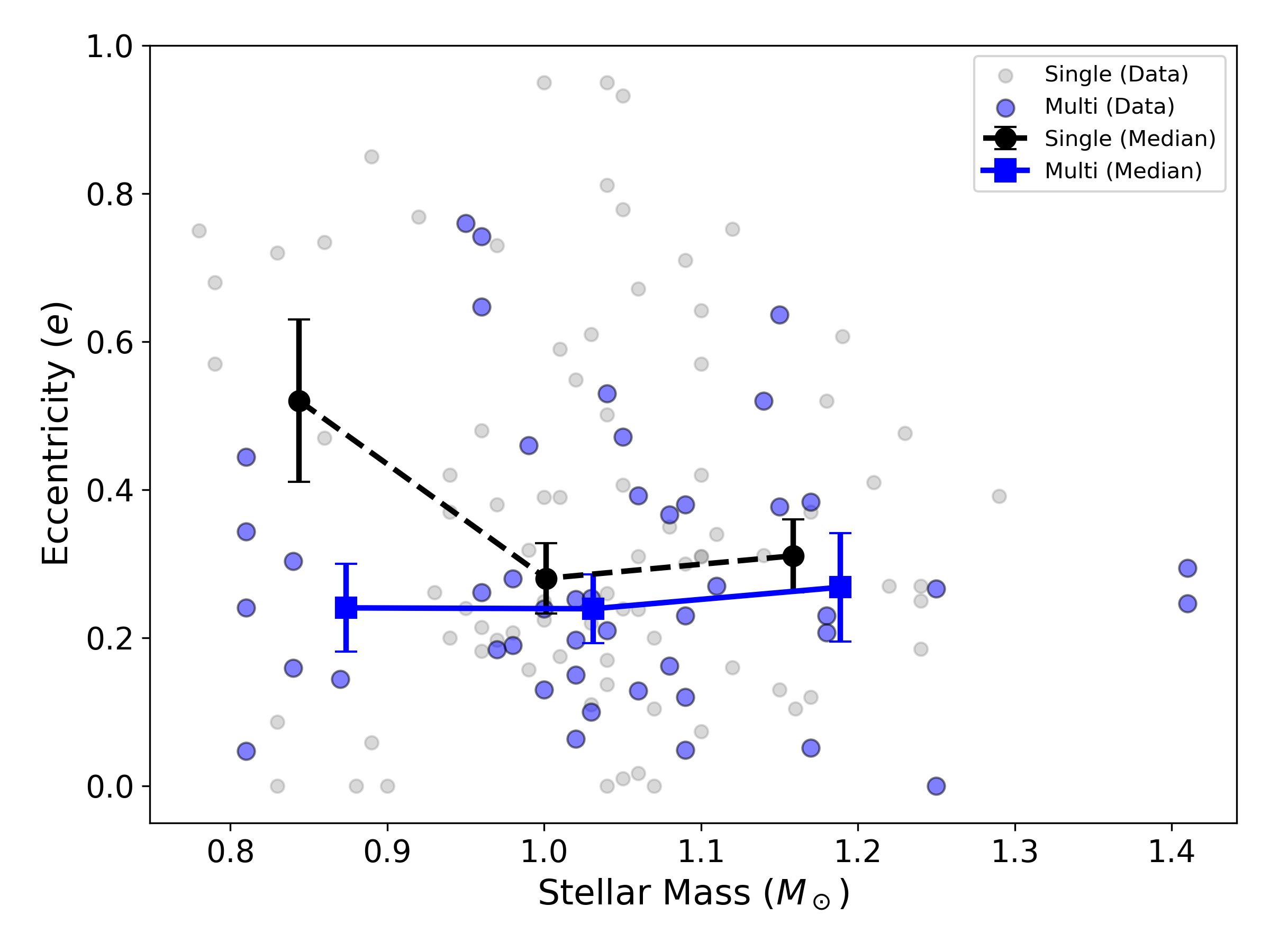}
  \caption{Orbital eccentricity as a function of host stellar mass ($M_\star$) for GPls in single-planet systems (grey) and multi-planet systems (blue). Scatter points represent individual planets. The black dashed line (circles) and the solid blue line (squares) trace the binned median eccentricities for single and multiple systems, respectively, with error bars indicating the standard error of the median. In contrast to the metallicity dependence (Fig.~\ref{fig:rosenthal_comp}), the two populations share nearly identical mean stellar masses ($\sim 1.03$--$1.04\,M_\odot$). The elevated eccentricity of single-giant systems persists across all stellar masses, confirming that the dynamical dichotomy is independent of $M_\star$.}
  \label{fig:ecc_mass}
\end{figure}

\twocolumn

\end{appendix}

\end{document}